\documentclass[aps,prd,twocolumn,showpacs,superscriptaddress,nofootinbib,10pt]{revtex4-2}

\usepackage{acronym}
\usepackage{amsfonts}
\usepackage{amsmath}

\usepackage{amssymb}
\usepackage{amsthm}
\usepackage{bm}
\usepackage{booktabs}
\usepackage{array}
\usepackage{cases}
\usepackage{comment}
\usepackage{float}
\usepackage{derivative}
\usepackage[table,dvipsnames]{xcolor}
\usepackage{enumerate}
\usepackage{epsfig}
\usepackage{etoolbox}
\usepackage{fancyref}
\usepackage{fancyhdr}
\usepackage[T1]{fontenc}
\usepackage{graphicx}
\usepackage{indentfirst}
\usepackage{latexsym}
\usepackage{mathrsfs}
\usepackage{mciteplus}
\usepackage{multirow}
\usepackage{rotating}
\usepackage{scrextend}
\usepackage{soul}
\usepackage{subfigure}
\usepackage{threeparttable}
\usepackage{verbatim}
\usepackage{hyperref}

\newcommand{\Tconf}{T_{\rm conf}}
\newcommand{\lamqK}{\boldsymbol{\lambda}_{\rm qK}}
\newcommand{\lamK}{\boldsymbol{\lambda}_{K}}
\newcommand{\lamKstar}{\boldsymbol{\lambda}_{K}^{*}}

\def\ACS{ASP Conf. Ser.}

\def\CMP{Commun. Math. Phys.}
\def\CQG{Class. Quant. Grav.}

\def\GRG{Gen. Relativ. Gravit.}

\def\JMP{J. Math. Phys.}
\def\LRR{Living Rev. Rel.}
\def\MNRAS{Mon. Not. R. Astron. Soc.}

\def\PR{Phys. Rev.}
\def\PRD{Phys. Rev. D}
\def\PRL{Phys. Rev. Lett.}
\def\PRSLA{Proc. R. Soc. Lond. A}

\def\RMP{Rev. Mod. Phys.}

\begin{document}

\title[The lifetime of the confusion problem in Kerr and quasi-Kerr EMRIs]{The lifetime of the confusion problem in Kerr and quasi-Kerr EMRIs}

\author{Pablo F. Muguruza}
\email{pfernandez@ice.csic.es}
\affiliation{Institut de Ci\`encies de l'Espai (ICE, CSIC), Campus UAB, Carrer de Can Magrans s/n, 08193 Cerdanyola del Vall\`es, Spain}
\affiliation{Institut d'Estudis Espacials de Catalunya (IEEC), Edifici RDIT, C/ Esteve~Terradas, 1, desp.~212, Castelldefels~08860, Spain}
\affiliation{Department of Physics, Universitat Aut\`onoma de Barcelona, Facultat de Ci\`encies, Edifici C, 08193 Bellaterra (Cerdanyola del Vall\`es), Spain}

\author{Carlos F. Sopuerta}
\email{carlos.f.sopuerta@csic.es}
\affiliation{Institut de Ci\`encies de l'Espai (ICE, CSIC), Campus UAB, Carrer de Can Magrans s/n, 08193 Cerdanyola del Vall\`es, Spain}
\affiliation{Institut d'Estudis Espacials de Catalunya (IEEC), Edifici RDIT, C/ Esteve~Terradas, 1, desp.~212, Castelldefels~08860, Spain}

\date{\today}

\begin{abstract}
Extreme mass-ratio inspirals (EMRIs) are among the most promising probes of the multipolar structure of the massive compact objects at the centers of galaxies, and they will be detectable by LISA. A well-known obstacle is the confusion problem, which states that for every non-Kerr signal there is a Kerr signal that can mimic it with shifted orbital parameters. We work with a quasi-Kerr spacetime that deviates from the Kerr geometry by a controlled deviation $\epsilon$ in the mass quadrupole. We show that for generic (eccentric and inclined) quasi-Kerr geodesics, there is always a Kerr geodesic that reproduces the three fundamental frequencies of the source and that, across the sampled parameter space, is more compact ($\Delta p<0$), more eccentric ($\Delta e>0$), and less inclined ($\Delta x>0$) than the source. We then evolve both orbits under adiabatic radiation reaction. The instantaneous degeneracy has a finite confusion lifetime, $\Tconf$, defined as the time it takes for the accumulated dephasing to reach one radian. We map $\Tconf$ over the source parameter space and find that it is mainly controlled by the initial semi-latus rectum, ranging from $\sim\!1$~yr in the strong field to well beyond the LISA mission duration in the weak field. The confusion problem is therefore neither simply solved nor unsolved, since it has a lifetime that depends on where the source sits in parameter space. We also show that the parameter bias persists throughout the inspiral and grows towards the strong-field regime, producing a characteristic drift in the Kerr parameters inferred from a quasi-Kerr signal. 
\end{abstract}

\maketitle

\tableofcontents

\section{Introduction}\label{sec:intro}

The Laser Interferometer Space Antenna (LISA)~\cite{LISA:2017pwj,Colpi:2024xhw} is a mission of the European Space Agency (ESA), in collaboration with the US National Aeronautics and Space Administration (NASA), to deploy the first gravitational-wave (GW) observatory in space (there are other planned similar observatories, like the TianQin~\cite{TianQin:2015yph} and Taiji~\cite{Hu:2017mde} missions). 
LISA consists of three identical spacecraft forming a nearly equilateral triangle with arms of about $2.5$ million km, connected by laser links. The constellation follows a heliocentric orbit about $20^\circ$, or roughly $50$ million km, away from the Earth. The plane of the triangle is inclined by $60^\circ$ with respect to the ecliptic, so the formation \emph{cartwheels} once per year. This motion modulates the detector response and, together with the Doppler modulation induced by the orbital motion, makes it possible to localize GW sources on the sky~\cite{Cutler:1997ta}. LISA will thus open the millihertz band of the GW spectrum, between $0.1$\,mHz and $1$\,Hz, which is inaccessible to current and planned ground-based detectors, whose sensitivity at low frequencies is limited by seismic and gravity-gradient noise.

LISA was selected as an ESA large-class mission in 2017~\cite{LISA:2017pwj}, following the successful demonstration of key technologies by the LISA Pathfinder mission, in particular the free fall of two test masses with a residual differential acceleration noise that meets the LISA requirements~\cite{Armano:2016bkm,Armano:2018kix,LISAPathfinder:2024ucp}. LISA was formally adopted by the ESA Senior Programme Committee (SPC) in January 2024, following the mission definition study (see~\cite{Colpi:2024xhw} for the LISA definition study report), with a launch planned for 2035. The nominal science phase lasts $4.5$ years, with possible extension to around $10$ years.

The main GW sources that LISA will target are:
(i) Massive black hole binaries (MBHBs), with masses of $\sim10^{4}$--$10^{7}\,M_\odot$, whose inspiral, merger, and ringdown fall within the LISA band, out to high redshift~\cite{Colpi:2024xhw};
(ii) extreme-mass-ratio inspirals (EMRIs), in which a stellar-mass compact object (a white dwarf, a neutron star, or a black hole, with mass in the range $\mu\sim1$--$10^{2}\,M_\odot$), captured by a MBH, slowly inspirals into it~\cite{Amaro-Seoane:2007osp,Babak:2017tow};
(iii) ultra-compact Galactic binaries (GBs), mostly double white dwarfs: of the millions of such systems in the Milky Way, about $10^{4}$ will be individually resolvable~\cite{Colpi:2024xhw}, including some $40$ already known systems, among them the so-called \emph{verification} binaries, which will be detected within the first months of observation~\cite{Kupfer:2023nqx}; the unresolved remainder forms a stochastic Galactic confusion foreground;
(iv) stellar-mass BH binaries (SBHBs), potential multi-band GW sources: LISA could observe the inspiral of the most massive and nearby ones years before they merge in the band of ground-based detectors~\cite{Sesana:2016ljz}, as for systems similar to GW150914~\cite{LIGOScientific:2016aoc} or GW250114~\cite{LIGOScientific:2025rid,LIGOScientific:2025wao}, although the expected number of such detections is small~\cite{Moore:2019pke};
(v) stochastic GW backgrounds (SGWBs) of cosmological origin, e.g.\ from first-order phase transitions at the electroweak/TeV scale~\cite{Caprini:2019egz}, cosmic strings~\cite{Auclair:2019wcv}, or non-standard inflationary scenarios~\cite{Bartolo:2016ami}.

These GW sources will allows us to develop a revolutionary science program around the LISA data, with very diverse science objectives~\cite{Colpi:2024xhw}, which will have a strong impact on astrophysics~\cite{LISA:2022yao}, cosmology~\cite{Tamanini:2016zlh,Laghi:2021pqk, LISACosmologyWorkingGroup:2022jok}, and fundamental physics~\cite{Gair:2012nm,Berti:2019xgr,Barausse:2020rsu, LISA:2022kgy}.  

In this work we focus on EMRIs and on their strong potential for fundamental physics (see, e.g.,~\cite{Berry:2019wgg,Datta:2019euh,Cardenas-Avendano:2024mqp}. 
Indeed, the fact that they are expected to complete around $\sim\!10^{4}$--$10^{5}$ orbital cycles within the LISA band, in the strong-field region of the MBH, before plunging. The emitted GWs  will therefore carry an exquisitely detailed map of the geometry of the putative central MBH~\cite{Amaro-Seoane:2007osp, Babak:2017tow}. 
This means that even a relatively small deviation from the classical Kerr geometry can leave a measurable imprint on the accumulated GW phase. 
This makes EMRIs particularly good probes to map, with unprecedented detail, the multipolar structure of the central object~\cite{Ryan:1995wh, Collins:2004na, Barack:2006pq,Sopuerta:2010fte,Sopuerta:2012hg} and to test the prediction of General Relativity that the exterior of an astrophysical BH in vacuum is described by the Kerr metric~\cite{Israel:1967wq,Hawking:1971vc,Carter:1971zc,Robinson:1975bv,Hawking:1973uf} against other alternatives (see also~\cite{Muguruza:2026ilb,Muguruza:2026hqn}). 

Here, we test the multipolar structure of the central object within General Relativity, where the tools for such analysis are most developed, although the same problem could be considered in specific alternative theories of gravity (see, e.g.~\cite{Sopuerta:2010fte,Cardenas-Avendano:2024mqp}). 
Following the \emph{no-hair} conjecture, and BH uniqueness theorems~\cite{Israel:1967wq,Carter:1971zc,Hawking:1971vc,Robinson:1975bv}, we can say that the exterior of a BH in equilibrium has a stationary, axisymmetric, and vacuum spacetime geometry, which is characterized only by the mass and the spin parameter, $(M,a)$, and hence it has to be described by the Kerr metric~\cite{Kerr:1963ud}.  On the other hand, it has also been shown that the external spacetime geometry of a compact object can be uniquely characterized by its mass and current multipole moments, defined at spatial infinity~\cite{Geroch:1970rg,Hansen:1974ro,Thorne:1980rm,Begin:1981rb,Backdahl:2005be} (see also~\cite{Fodor:1989gf}): $(M_\ell,J_\ell)$, where $M_\ell$ and $J_\ell$ denote the Geroch-Hansen mass and current multipole moments~\cite{Geroch:1970rg,Hansen:1974ro}, respectively. For a Kerr BH, these multipoles follow the following simple relations as functions of the mass and spin:
\begin{equation}
M^{}_\ell+\mathrm{i}\,J^{}_\ell = M (\mathrm{i}a)^\ell\,.    
\label{eq:kerr-multipoles}
\end{equation}
Hence, the odd mass moments and the even current moments vanish, and the remaining ones are determined by the first two. In particular, the mass quadrupole moment is $M_2=-Ma^2$, so that a measurement of $M_2$, together with $M$ and $a$, provides a test of the Kerr nature of the central object.

By introducing a controllable and small deviation in these
multipole moments while keeping the mass and the spin fixed, 
\begin{equation}\label{eq:multipoledev}
M^{}_\ell = M_\ell^\mathrm{K} + \delta M^{}_\ell, 
\qquad 
J^{}_\ell = J_\ell^\mathrm{K} + \delta J^{}_\ell\,,
\end{equation}
where $M_\ell^{\rm K}$ and $J_\ell^{\rm K}$ are the Kerr values of Eq.~\eqref{eq:kerr-multipoles}, we can test the Kerr nature of the primary of a given EMRI.
To realize this scenario in practice, we describe the primary by the quasi-Kerr metric of Glampedakis and Babak~\cite{Glampedakis:2005cf}, which consists of the Kerr metric plus a stationary and axisymmetric linear perturbation,
\begin{equation}
g^{}_{\alpha\beta} = g_{\alpha\beta}^\mathrm{K} + \epsilon\, h^{}_{\alpha\beta} + O(a\epsilon,\epsilon^{2})\,,
\label{eq:metric_ansatz}
\end{equation}
where $h_{\alpha\beta}$ is constructed from the Hartle--Thorne metric~\cite{Hartle:1967he,Hartle:1968si} and modifies only the mass quadrupole moment. The amplitude of the modification is controlled by the dimensionless parameter $\epsilon$, that is
\begin{equation}
\mathcal{Q} = \mathcal{Q}^{K} - \epsilon M^3, \qquad \mathcal{Q}^{K} = -J^2/M \,,
\label{eq:quad_dev}
\end{equation}
where $J = Ma$ and we have defined $M_2=-Ma^2\equiv \mathcal{Q}^{K}$ [see Eq.~\eqref{eq:multipoledev}], as the Kerr mass quadrupole. We have introduced the superscript '$K$' to avoid conflict between the mass quadrupole $\mathcal{Q}^K$ ($=M_2$) and the Carter constant $Q$ associated with Kerr geodesics. 
The orbital motion of the secondary follows, to zeroth
order in the mass ratio, geodesic motion of the quasi-Kerr spacetime. For $\epsilon=0$, these are Kerr geodesics, which form an integrable system: the Hamilton-Jacobi equation separates~\cite{Carter:1968rr} in Boyer-Lindquist coordinates~\cite{Boyer:1966qh}, which gives a fourth constant of motion, the Carter constant. Together with the rest mass of the secondary, $\mu$, its energy $E$ and its angular momentum along the spin axis of the primary, $L_z$, makes geodesic motion Liouville-integrable (see, e.g.~\cite{Jose:1998bt}). This fact can be traced to the existence of hidden symmetry, associated with a Killing tensor~\cite{Walker:1970un,Carter:1977pq}, which is the square of a Killing--Yano tensor~\cite{Penrose:1973um} and is related to the algebraically special, Petrov type D, structure of the Kerr spacetime (see also~\cite{Chandrasekhar:1983,Frolov:2017kze}).

With the constants of motion normalized per unit mass of the secondary, Kerr geodesics can be characterized by the three constants of motion $(E,L_z,Q)$. In the case of bound orbital motion ($E<1$), the relevant one for EMRIs, it can be decomposed into three periodic components, each characterized by a fundamental frequency. This decomposition is very clear when the motion is parametrized by the Mino time~\cite{Mino:2003yg}, in terms of which the radial and polar motions decouple. The radial coordinate then oscillates periodically between the periapsis, $r_p$, and the apoapsis, $r_a$ and, for non-equatorial orbits, the polar coordinate oscillates periodically and symmetrically about the equatorial plane, between $\theta_{\min}$ and $\pi-\theta_{\min}$. In the language of classical mechanics~\cite{Jose:1998bt}, both motions are \emph{librations}: in the plane spanned by each coordinate and its conjugate momentum, the trajectory traces a closed curve, oscillating between two turning points at which the momentum vanishes. The azimuthal motion, instead, is a \emph{rotation}: $\phi$ is an angle, defined modulo $2\pi$, that advances without bound, while its conjugate momentum is a periodic function of $\phi$ with period $2\pi$. In Kerr this periodicity is trivial, since $\phi$ is an ignorable coordinate and its conjugate momentum is the conserved $z$-component of the angular momentum, $L_z$.

Then, we can alternatively label bound orbits by the semi-latus rectum $p$, the eccentricity $e$, and the inclination $\iota$, defined from the turning points of the periodic motion just described: the periapsis and apoapsis radii, 
\begin{equation}
r^{}_{p}=  \frac{pM}{1+e} \qquad \mathrm{and} \qquad r^{}_{a}= \frac{pM}{1-e} \,,  
\label{radial-turning-points}
\end{equation}
and the minimum polar angle $\theta_{\min}$, from where we can define the inclination as 
\begin{equation}
\iota = \frac{\pi}{2} - \mathrm{sign}(L^{}_z)\theta^{}_{\min} \,.    
\label{polar-turning-point}
\end{equation}
so that $\iota$ varies from $0$ for prograde equatorial orbits, through $\pi/2$ for polar orbits, to $\pi$ for retrograde equatorial orbits. 
It is important to mention that, for bound orbits in Kerr, there is a one-to-one correspondence between the constants of motion $(E,L_z,Q)$ and the orbital parameters $(p,e,\iota)$~\cite{Schmidt:2002qk}.  Another possibility is to parametrize bound geodesics in terms of the action variables, $(J_r,J_\theta,J_\phi)$, which exist thanks to the integrable character of the geodesics (see Appendix~\ref{app:action-angle-variables}). In this sense, it is important to mention that the map $(E,L_z,Q)\mapsto(J_r,J_\theta,J_\phi)$ is smooth with non-vanishing Jacobian. Therefore, the actions provide coordinates on the space of bound geodesics, equivalent to $(E,L_z,Q)$ or $(p,e,\iota)$. They degrade only at the boundaries of the definition domain and on polar orbits. Indeed, for circular and equatorial orbits, $J_r=0$ and $J_\theta=0$, respectively, and the corresponding angle variables become undefined. For polar orbits, $J_\theta$ is not differentiable with respect to $L_z$; in the Schwarzschild limit, for instance, $J_\theta=L-|L_z|$, with $L$ the total angular momentum. As the separatrix is approached, $J_r$ remains finite but $\partial J_r/\partial E$ diverges, since the radial period diverges and $\Omega^r=\partial E/\partial J_r\to0$. 

The actions are, however, a more faithful label than the fundamental frequencies. Since $\Omega^i=\partial E/\partial J_i$, the Jacobian matrix of the map $J\mapsto\Omega$ is the Hessian $\partial^2E/\partial J_i\partial J_j$, whose determinant vanishes on the singular surface responsible for the isofrequency pairing of Kerr geodesics~\cite{Warburton:2013yj}.  On this surface, the frequencies cease to be valid local coordinates on the space of bound geodesics, while the actions remain so. Distinct orbits sharing the same three frequencies are thus distinguished by their constants of motion, their orbital parameters, or, provided the action map is globally injective, by their actions, but not by their frequencies.

These properties make the actions particularly well suited for the comparison between Kerr and quasi-Kerr orbits. In the quasi-Kerr spacetime, $E$ and $L_z$ remain exact constants of motion, but the Carter constant is not. On the non-resonant tori that persist under the deformation, however, $J_r$ and $J_\theta$ are still defined as loop integrals over the deformed cycles and remain conserved, while the orbital parameters $(p,e,\iota)$ remain well defined through the turning points of the motion. To first order in canonical perturbation theory, the energy as a function of the actions becomes $E_{\rm qK}(J)=E_{\rm K}(J)+\epsilon\,\langle H_1\rangle(J)+O(\epsilon^2)$, where $\langle H_1\rangle$ denotes the average of the perturbation over the unperturbed torus. The frequency shifts then follow as $\delta\Omega^i=\partial\langle H_1\rangle/\partial J_i$.

A central obstacle to tests of fundamental physics with EMRIs is the so-called \emph{confusion problem}, which states that, during a certain amount of time,  
for every non-Kerr-EMRI signal there is a Kerr-EMRI signal that can reproduce the same three fundamental frequencies, making the two very hard to distinguish~\cite{Glampedakis:2005cf}.
How distinguishable the two signals actually are depends on the signal duration and on the signal-to-noise ratio~\cite{Shen:2025svs}, which we quantify in Sec.~\ref{subsec:threshold}.
To study this important question, following~\cite{Glampedakis:2005cf,Barausse:2006vt,Moore:2017lxy} we use a setup in which we have a Kerr counterpart that 
shares the same mass and spin as the quasi-Kerr primary,
and reproduces the same fundamental frequencies by adjusting only its orbital parameters. 
We plan in future work to consider a more general treatment where we also allow for the mass and spin of the primary to vary, but for the time being, our priority is to illustrate in detail how the confusion problem arises and its possible impact, and  how it is broken by radiation reaction.  There is already work where mass and spin are allowed to vary in a Kerr-MOG (MOG = modified gravity) spacetime~\cite{Qiao2024}.

In this paper, we investigate the confusion problem for generic (eccentric and inclined) orbits, generalizing in this way the work of~\cite{Glampedakis:2005cf}
for the case of equatorial orbits, and we study how radiation reaction breaks the degeneracy.
To this end, we introduce the \emph{confusion lifetime}, $\Tconf$, a quantity that plays the role of a figure of merit in our study. 
It is defined as the time it takes for an EMRI on a quasi-Kerr orbit to accumulate a dephasing of $1\,$radian with respect to the corresponding Kerr orbit counterpart, at which point the two signals start to become distinguishable. 
At the geodesic level (zeroth order in the mass ratio), we always find a Kerr geodesic that matches the three fundamental frequencies of the quasi-Kerr orbit. This match comes with a systematic bias in the orbital parameters: the matching Kerr geodesic is more compact, more eccentric, and less inclined than the original quasi-Kerr orbit. 
When we include adiabatic radiation reaction, we show that this degeneracy has a finite lifetime $\Tconf$. Mapping $\Tconf$ over the plane of initial orbital parameters $(p_0,e_0)$, we find that it is governed mainly by the initial semi-latus rectum, $p_0$. 
As a result, strong-field sources become distinguishable within the LISA mission lifetime, whereas weak-field sources remain confused throughout it.
Moreover, the parameter bias found at the geodesic level persists along the inspiral, growing as the orbit moves deeper into the strong-field regime.

~

\noindent\emph{Plan of the paper}. This paper is structured as follows. 
In Sec.~\ref{sec:spacetime}, we describe the quasi-Kerr metric adopted for the EMRI primary and compute, for generic orbits, the first-order shift in the fundamental frequencies induced by the quadrupole deviation, whose numerical convergence we validate in Sec.~\ref{subsec:validation}.
In Sec.~\ref{sec:geodesic-confusion}, we formulate the confusion problem at the geodesic level and show that every quasi-Kerr orbit has a Kerr counterpart with the same three fundamental frequencies, leading to a degeneracy between the two models, with direct implications for EMRI detection and parameter estimation.
In Sec.~\ref{sec:part2}, we evolve both the quasi-Kerr inspiral and its frequency-matched Kerr counterpart under adiabatic radiation reaction, compute the confusion lifetime from their accumulated dephasing, map it over the space of initial orbital parameters, and discuss its dependence on the distinguishability threshold and on the SNR (Sec.~\ref{subsec:threshold}).
In addition, since the orbit is locally well approximated by a geodesic, we also solve the frequency-matching problem at each instant along the inspiral, which defines a time-dependent bias between the instantaneous Kerr counterpart and the quasi-Kerr orbit. 
Finally, in Sec.~\ref{sec:conclusion} we summarize our findings and outline some future directions. All the technical details of the computations required by this work are collected in the appendices. 
Appendix~\ref{app:action-angle-variables} introduces the action-angle variables for Kerr bound geodesics, 
Appendix~\ref{app:metric-functions} gives the metric functions of the quasi-Kerr spacetime, 
Appendix~\ref{app:quadrature} presents the Kerr potentials and the regularized quadrature, and
Appendix~\ref{app:actions}  gives the derivatives of the actions and the orbit-averaged frequency corrections. 

~

In this work, we use geometric units in which $G=c=1$. In these units, every physical quantity has dimensions of a power of mass, and we express each of them in units of the corresponding power of the EMRI primary mass, $M$. For instance, lengths and times are measured in units of $M$, frequencies in units of $M^{-1}$, and spin angular momentum of the primary, $J=Ma$, in units of $M^{2}$.

\section{The EMRI confusion problem: Assumptions and methodology}
\label{sec:problem}
 
In this section, we provide a formulation of the EMRI confusion problem in a way that is useful to understand what can we expect from the analysis of the LISA data. At the same time, we make explicit the assumptions and hypotheses that underlie our study.  
We start by describing the physical setup and the approximations adopted (Sec.~\ref{sec:setup}). We then outline the three ingredients of our analysis, which are developed in the following sections: the frequency-matching problem at the geodesic level, solved in Sec.~\ref{sec:geodesic-confusion}; the evolution under adiabatic radiation reaction and the resulting confusion lifetime, computed in Sec.~\ref{sec:part2}; and the criterion we adopt to decide when the two signals become distinguishable, which we relate to the standard indistinguishability criterion of Ref.~\cite{Lindblom:2008cm} and apply it in Sec.~\ref{subsec:threshold}.

\subsection{Physical setup and assumptions}
\label{sec:setup}
 
We consider a typical LISA EMRI, in which a compact object of mass $\mu$ inspirals into a massive primary of mass $M\sim10^{5}$--$10^{6}\,M_\odot$, so that the mass ratio is $q\equiv\mu/M\sim10^{-6}$--$10^{-4}$. Such systems complete $\sim10^{4}$--$10^{5}$ cycles in the LISA band and are expected to be detected with signal-to-noise ratios (SNRs) $\rho\gtrsim20$~\cite{Babak:2017tow}.  Our goal is to compare two descriptions of the primary: (i) The standard one in which the primary is a Kerr BH and serves as reference; and (ii) A \emph{quasi-Kerr} primary, described by the metric of~\cite{Glampedakis:2005cf} (see Sec.~\ref{subsec:geometry}), whose mass quadrupole moment differs from the Kerr value by $-\epsilon M^{3}$ [Eq.~\eqref{eq:quad_dev}], while all higher multipole moments are left unchanged at this order.

Throughout this work we adopt the following assumptions: 
(A1) \emph{Small deviations}. The deviation parameter satisfies $|\epsilon|\ll 1$, and we work to first order in $\epsilon$, neglecting the $O(a\epsilon,\epsilon^{2})$ terms in Eq.~\eqref{eq:metric_ansatz} and any deviation from Kerr in the higher multipole moments.
(A2) \emph{Adiabatic inspiral of a point particle}. The secondary is treated as a non-spinning point particle. On the orbital timescale its motion is a geodesic of the primary's spacetime, and on the longer radiation-reaction timescale it evolves adiabatically under orbit-averaged fluxes, computed with the prescription of Ref.~\cite{Gair:2005ih}, which provides approximate post-Newtonian expressions for the adiabatic rates of change of $(E,L_z,Q)$ for generic Kerr inspirals, improved with fits to Teukolsky-based fluxes. In this way, we neglect conservative self-force effects and all other post-adiabatic corrections. These contribute an $O(1)$ phase error over a complete inspiral through the strong-field regime~\cite{Hinderer:2008dm}, but they are common to both EMRIs up to corrections of relative order $\epsilon$; so their contribution to the \emph{relative} dephasing is $O(\epsilon)$\,rad, negligible compared with the threshold of Sec.~\ref{subsec:threshold}. 
(A3) \emph{Common primary and secondary parameters}. Both EMRIs share the same secondary and are evolved with the same flux formulas, evaluated at their respective orbital parameters. In particular, the $O(\epsilon)$ correction to the fluxes induced by the quadrupole deviation is neglected. The Kerr counterpart has the same mass $M$ and spin $a$ as the quasi-Kerr primary. Then, the two systems differ only in the quadrupole moment of the primary and, as a consequence of the frequency matching, in their orbital parameters.
(A4) \emph{No resonances}. A generic stationary and axisymmetric deformation of Kerr does not preserve the Carter constant, so the quasi-Kerr geodesic problem is not integrable in general. Away from resonances, the invariant tori of Kerr survive deformed at $O(\epsilon)$, and each orbit can be labelled by its orbital parameters and assigned three well-defined fundamental frequencies. Near tori with commensurate radial and polar frequencies, resonant layers of width $O(|\epsilon|^{1/2})$ may appear. We do not consider these, nor the transient resonances induced by the self-force~\cite{Flanagan:2010cd}.
(A5) \emph{Isolated vacuum system}. We neglect environmental effects~\cite{Barausse:2014tra}, such as accretion discs, dark-matter distributions, or perturbations from third bodies.
(A6) \emph{Idealized detector}. The two systems are compared at the level of their intrinsic dynamics. The LISA response, the time-delay interferometry, and noise features such as non-stationarities, data gaps, or the Galactic confusion foreground are not modelled. The detector enters only through the noise-weighted inner product and the SNR in Sec.~\ref{subsec:threshold}.

\subsection{Our analysis of the EMRI confusion problem}
A deviation from the Kerr metric in the EMRI primary modifies the orbital dynamics of the secondary and, as a consequence, the frequencies of the emitted radiation. These frequencies are determined by the orbital parameters, which are not known a priori and have to be inferred from the same signal. The effect of the deviation may then be compensated, at least partially, by a change in the orbital parameters, so that an EMRI around a non-Kerr object can be mimicked, at least for some time, by an EMRI around a Kerr BH with different orbital parameters~\cite{Glampedakis:2005cf,Barausse:2006vt}. An analysis based on Kerr templates might then fail to reveal the deviation, and would return biased orbital parameters. Since the two systems respond differently to the emission of gravitational waves, radiation reaction must eventually break the degeneracy. The relevant question is therefore not whether the confusion exists, but how long it lasts compared with the duration of the LISA mission.

To answer this question, we first introduce the quasi-Kerr metric and compute the deviations it induces in the orbital frequencies (Sec.~\ref{sec:spacetime}). We then consider the confusion problem at the geodesic level (Sec.~\ref{sec:geodesic-confusion}), where it reduces to the EMRI \emph{frequency-matching problem}: given a quasi-Kerr orbit with parameters $\boldsymbol{\lambda}^{}_{\rm qK}$, find the Kerr geodesic, around a BH with the same mass and spin, whose orbital parameters $\boldsymbol{\lambda}^{}_{\rm K}$ satisfy $\Omega^{i}_{\rm K}(\boldsymbol{\lambda}^{}_{\rm K})=\Omega^{i}_{\rm qK}(\boldsymbol{\lambda}^{}_{\rm qK})$, with $i\in (r,\theta,\phi)\,$. Finally, we include radiation reaction in the adiabatic approximation and determine to that extent it breaks the degeneracy (Sec.~\ref{sec:part2}), using  a dephasing criterion that we relate to the standard indistinguishability criterion of Ref.~\cite{Lindblom:2008cm}.

\section{The quasi-Kerr spacetime and EMRI fundamental frequencies}\label{sec:spacetime}

In this section, we describe in detail the quasi-Kerr spacetime of Ref.~\cite{Glampedakis:2005cf}, study generic bound geodesic in it, and derive the first-order shift in their fundamental frequencies induced by the quadrupole deviation, whose numerical convergence we validate in Sec.~\ref{subsec:validation}.

\subsection{The quasi-Kerr geometry}\label{subsec:geometry}
We start with the Hartle--Thorne (HT) metric~\cite{Hartle:1968si}, which describes the spacetime outside a slowly and rigidly rotating, axially symmetric, and stationary body, to second order in its angular velocity, in terms of its mass, angular momentum, and mass quadrupole moment. The HT metric is well suited for the purposes of this study for two reasons. First, it is not expanded in inverse powers of the radial coordinate $r$, and therefore it behaves well in the strong field regime, where deviations from the Kerr geometry are more relevant. Second, it allows to isolate the leading-order quadrupole moment deviation and hence we can extract from it the metric perturbations $h_{\alpha\beta}$ of Eq.~\eqref{eq:metric_ansatz}. In this work, we do not include deviations in multipoles moments beyond the quadrupole (some progress has been made in~\cite{Gair:2007kr,Vigeland:2009pr, Vigeland:2010xe, Vigeland:2011ji,Johannsen:2011dh,Muguruza:2026ilb,Muguruza:2026hqn}.

In HT coordinates $(t,r,\theta,\phi)$, and to second order in the spin, the HT metric reads
\begin{eqnarray}
g_{tt}^\mathrm{HT} & = & -\left(1 - \frac{2M}{r}\right) \left[1 + j^2 F^{}_1 + \mathsf{q} F^{}_2\right]\,, \\[2mm]
g_{rr}^\mathrm{HT} & = & \frac{1}{1 - \frac{2M}{r}} \left[1 + j^2 G^{}_1 - \mathsf{q} F^{}_2 \right] \,, \\[2mm]
g_{\theta \theta}^\mathrm{HT} & = & r^2 \left[1 + j^2 H^{}_1 + \mathsf{q} H^{}_2\right]\,, \\[2mm]
g_{\phi \phi}^\mathrm{HT} & = & r^2 \sin^2\theta \left[1 + j^2 H^{}_1 + \mathsf{q} H^{}_2 \right]\,, \\[2mm]
g_{t \phi}^\mathrm{HT} & = & -\frac{2 M^2 j}{r} \sin^2\theta \,,
\label{metricHT}
\end{eqnarray}
where 
\begin{equation}
j \equiv \frac{J}{M^2}=\frac{a}{M} \qquad \mathrm{and} \qquad \mathsf{q} \equiv - \frac{\mathcal{Q}}{M^3} = -\frac{M_{2}}{M^{3}}\,,   
\end{equation}
are the dimensionless spin parameter and the dimensionless (reduced) mass quadrupole moment, respectively, and the functions $F_{1,2}(r,\theta)$, $G_{1}(r,\theta)$, and $H_{1,2}(r,\theta)$ are the slow-rotation quadrupole correction functions given in Glampedakis \& Babak~\cite{Glampedakis:2005cf}. 
We parametrize the deviation of the quadrupole from its Kerr value by writing
\begin{equation}\label{quadpert}
\mathsf{q} = j^2 + \epsilon \,,
\end{equation}
which is equivalent to Eq.~\eqref{eq:quad_dev}.
In the limit $\epsilon\to0$ we recover the HT representation of the Kerr metric. The parameter $\epsilon$ is a dimensionless quantity that quantifies the deviation of the mass quadrupole from the Kerr value $\mathcal{Q}_K=-J^2/M$ at fixed mass and spin. In the limit $\epsilon\to0$, we recover the Kerr metric to second order in the spin, written in HT coordinates. For $\epsilon>0$,  the object is more oblate than a Kerr BH with the same mass and spin, that is, its mass quadrupole is more negative, while for $\epsilon<0$ it is less oblate.  In both cases, the Kerr relation $M_2=-Ma^{2}$ is violated.

We then transform the HT metric with $\mathsf{q}=j^{2}+\epsilon$ to quasi-Boyer--Lindquist coordinates, that is, coordinates that reduce to the Boyer--Lindquist ones~\cite{Boyer:1966qh} for $\epsilon=0$. Replacing the $O(\epsilon^{0})$ part by the exact Kerr metric and keeping only the terms linear in $\epsilon$, we obtain the metric perturbation $h_{\alpha\beta}$ of Eq.~\eqref{eq:metric_ansatz}, with the $O(a\epsilon)$ terms neglected~\cite{Glampedakis:2005cf}. The radial functions $\mathcal{F}_{1,2}(r)$ that define its components, which enter the geodesic equations of the quasi-Kerr spacetime, are given in Appendix~\ref{app:metric-functions}.

\subsection{Perturbed dynamics and the frequency shift}\label{subsec:dynamics}
For generic (eccentric and inclined) orbits, the  Hamilton--Jacobi equation of the quasi-Kerr spacetime does not separate in  quasi-Boyer--Lindquist coordinates. Therefore, no exact analogue of the Carter constant in available, and the geodesics cannot be obtained by quadratures.  However, since the deviation is small, we can use canonical perturbation theory~\cite{Jose:1998bt} to study the motion.  
To first order in $\epsilon$, and away from resonances, the perturbed orbits remain on invariant tori, deformed at $O(\epsilon)$ with respect to the Kerr ones, and labelled by actions that undergo no secular change. The turning points and the coordinates along the orbit acquire $O(\epsilon)$ corrections, but these remain bounded in time. The only secular effect of the deviation is a shift of the fundamental frequencies, which leads to a phase difference that grows linearly in time.

In this work, we computed the shift in the fundamental frequencies of bound Kerr geodesics induced by a deviation in the leading order mass quadrupole. The calculation is done in two steps. First, for a source orbit described by $(p,e,x)$, where 
\begin{equation}
x \equiv \cos\iota\,,
\end{equation}
we compute the Kerr constants of motion $(E,L_z,Q)$, the radial and polar turning points, and the Kerr fundamental frequencies with the \textsc{KerrGeoPy} package~\cite{Park:2024sjj} of the Black Hole Perturbation Toolkit~\cite{BHPToolkit}, which implements the analytic expressions of~\cite{Schmidt:2002qk,Fujita_2009}. Second, we compute the first-order correction induced by the quadrupolar deviation, averaged over the unperturbed Kerr geodesic, $\delta\Omega_i$. The result is a frequency triplet
\begin{equation}\label{eq:freq_shift}
\Omega_i^{\rm qK} = \Omega_i^{\rm K} + \epsilon\,\delta \Omega^{}_i+O(\epsilon^2)\,,
\qquad i\in (r,\theta,\phi)\,.
\end{equation}

We write the Hamiltonian of the secondary in the quasi-Kerr spacetime as $H=H_0+\epsilon H_1$, where $H_0$ is the integrable Hamiltonian of geodesic motion in Kerr, parametrized by Mino time, and $H_1$ is the correction induced by the quadrupolar perturbation 
\begin{equation}
H_1=-\tfrac{1}{2}\Sigma\,h^{\alpha\beta}p_\alpha p_\beta \,,    
\end{equation}
where $\Sigma$ is the usual Kerr function, $\Sigma \equiv r^{2}+a^{2}\cos^{2}\theta$, and the indices in $h^{\alpha\beta}$ are raised with the Kerr metric. 
In order to obtain the change in the fundamental frequencies due to the modified quadrupole, to first order in $\epsilon$, we compute the derivatives of the orbit-averaged perturbed Hamiltonian $H_1$ with respect to the actions, 
\begin{equation}
\delta\Upsilon^{\alpha}=\frac{\partial\langle H_1\rangle}{\partial I_\alpha}\,,\qquad I_\alpha=(-E,J_r,J_\theta,J_\phi)\,,
\label{eq:dUpsilon}
\end{equation}
with the average taken over the unperturbed radial and polar motion and $I_\alpha=(-E,J_r,J_\theta,J_\phi)$. The derivatives with respect to the actions of the system are computed with the action-angle formalism of Ref.~\cite{Schmidt:2002qk}. We convert from Mino time to the observable coordinate-time frequencies through 
\begin{equation}
\Omega^{}_i=\frac{\Upsilon^{}_i}{\Gamma}\,, \quad \mathrm{with} \quad \Gamma\equiv\Upsilon^t\quad \mathrm{and} \quad i\in(r,\theta,\phi)\,.
\end{equation}
This yields the shift $\delta\Omega_i$ of the Kerr fundamental frequencies due to the quadrupole perturbation $\epsilon$, given in \ref{eq:freq_shift}.  Since this scheme applies to generic bound orbits, it allows us to study the confusion problem over the whole $(p,e,x)$ domain in the following sections.

The Kerr potentials and the regularized quadrature used to compute the orbit averages are given in Appendix~\ref{app:quadrature}, and the derivatives with respect to the actions and the resulting frequency corrections in Appendix~\ref{app:actions}.

\subsection{Numerical validation}\label{subsec:validation}
We now check the numerical reliability of the first-order frequency shifts $\delta \Omega_i$. Table~\ref{tab:validation_quadrature} shows the convergence of the Gauss-Legendre quadrature. For each representative orbit we recompute $\delta \Omega_i$ at $N=48,72,96,128,160$ nodes and report the largest relative change between successive values of $N$. The error is at the level of $10^{-12}$ or below; it is largest for the weak-field orbit, where the shifts themselves are smallest. Table~\ref{tab:validation_weak_field} shows the expected decay of the relative shifts as the orbit moves to larger $p$, away from the strong-field region, confirming the weak-field behavior of the quadrupolar correction.

\begin{table}[t]
\caption{Convergence of the Gauss--Legendre quadrature for $\delta\Omega_i$, for three representative orbits ranging from the strong-field to the weak-field regime, with eccentricities in the range $e=0.1$--$0.5$, at fixed inclination $\iota=20^\circ$. The last column shows the largest relative change in $\delta\Omega_i$ between successive numbers of nodes, $N=48$, $72$, $96$, $128$, and $160$.}
\label{tab:validation_quadrature}
\begin{ruledtabular}
\begin{tabular}{l|cccc}
Case & $p$ & $e$ & $\iota\,[^\circ]$ & Max.\ successive change \\[1mm]
\hline\\[-2mm]
Strong field & 6.20 & 0.50 & 20.0 & $2.31\times10^{-13}$ \\[2mm]
Fiducial     & 7.00 & 0.30 & 20.0 & $6.41\times10^{-13}$ \\[2mm]
Weak field   & 9.00 & 0.10 & 20.0 & $3.88\times10^{-12}$
\end{tabular}
\end{ruledtabular}
\end{table}

\begin{table}[t]
\caption{Decay of the relative quasi-Kerr frequency shifts with the semi-latus rectum $p$, for $a=0.7\,M$, $e=0.3$, $\iota=20^\circ$, and $\epsilon=0.01$.}
\label{tab:validation_weak_field}
\begin{ruledtabular}
\begin{tabular}{cccc}
$p$ & $|\epsilon\,\delta\Omega_r/\Omega_r|$ & $|\epsilon\,\delta\Omega_\theta/\Omega_\theta|$ & $|\epsilon\,\delta\Omega_\phi/\Omega_\phi|$ \\
\hline\\[-2mm]
10.0 & $3.18\times10^{-8}$ & $2.90\times10^{-8}$ & $4.16\times10^{-9}$ \\[1mm]
12.0 & $1.18\times10^{-8}$ & $1.09\times10^{-8}$ & $1.28\times10^{-9}$ \\[1mm]
15.0 & $3.57\times10^{-9}$ & $3.36\times10^{-9}$ & $3.08\times10^{-10}$ \\[1mm]
20.0 & $7.90\times10^{-10}$ & $7.55\times10^{-10}$ & $4.97\times10^{-11}$ \\[1mm]
30.0 & $9.73\times10^{-11}$ & $9.44\times10^{-11}$ & $3.89\times10^{-12}$ \\[1mm]
50.0 & $7.19\times10^{-12}$ & $7.06\times10^{-12}$ & $1.62\times10^{-13}$ \\
\end{tabular}
\end{ruledtabular}
\end{table}

\section{The geodesic confusion problem}\label{sec:geodesic-confusion}
In this section we present and deal with the confusion problem at the geodesic level. Using the quasi-Kerr fundamental frequencies derived in Sec.~\ref{sec:spacetime}, we show that, all the generic orbits considered, there exists a Kerr geodesic that reproduces the three fundamental frequencies of the quasi-Kerr orbit, and we quantify the resulting bias in the orbital parameters. We then assess the robustness of this result over a wide range of spin and inclination configurations.

\subsection{Frequency-matched Kerr counterpart and parameter bias}\label{subsec:mimic}
Once we have developed the machinery to compute the quasi-Kerr fundamental frequencies, we can now solve the frequency-matching problem and illustrate the confusion problem explicitly. 
We consider $750$ quasi-Kerr source orbits distributed over the $(p,e)$ plane, spanning $p\in[5.5,10]$ and $e\in[0.05,0.70]$, with uniform spacing given by $\Delta p\simeq0.09$ and $\Delta e\simeq0.046$. All these configurations have fixed $a=0.7\,M$, $\iota=20^\circ$ (i.e., $x=\cos\iota\simeq0.940$), and $\epsilon=0.01$. 
For each individual source orbit with parameters $\boldsymbol{\lambda}=(p,e,x)$, we compute the perturbed quasi-Kerr frequency triplet
$\boldsymbol{\Omega}_{\rm qK}=(\Omega_r^{\rm qK},\Omega_\theta^{\rm qK},\Omega_\phi^{\rm qK})$ and search for the Kerr geodesic, with the same $M$ and $a$, whose parameters $\boldsymbol{\lambda}_K=(p_K,e_K,x_K)$ satisfy $\boldsymbol{\Omega}_K(\boldsymbol{\lambda}_K)=\boldsymbol{\Omega}_{\rm qK}(\boldsymbol{\lambda})$, which forms the basis of the confusion problem. 
The difference between the parameters of this Kerr counterpart and those of the source orbit,
\begin{equation}
\Delta\boldsymbol{\lambda} = (p^{}_{\rm K}-p,\,e^{}_{\rm K}-e,\,x^{}_{\rm K}-x)\,,
\label{eq:bias}
\end{equation}
is a measure of the bias in the orbital parameters that would result from interpreting the frequencies of the quasi-Kerr orbit with Kerr geodesics.

We find that of the $750$ source orbits, $715$ admit a bound Kerr counterpart with the same three fundamental frequencies. For the remaining $35$, which are bound quasi-Kerr orbits lying close to the separatrix, the would-be Kerr counterpart lies beyond the Kerr separatrix, so that no bound Kerr geodesic reproduces their fundamental frequencies.
This is a direct consequence of the parameter bias discussed below: since the Kerr counterpart is tighter than the source orbit, and the bias is $O(\epsilon)$, source orbits within a distance of $O(\epsilon)$ from the separatrix are mapped beyond it. For these orbits, the confusion problem does not arise even at the geodesic level, at least within our setup, in which the mass and spin of the Kerr counterpart are fixed.
For all the $715$ successful cases, the matching is solved to numerical precision: the relative residuals, defined as the fractional differences between the frequencies of the Kerr counterpart and the target quasi-Kerr frequencies, have a median of $7.66\times10^{-15}$ and a maximum of $3.70\times10^{-12}$, the latter limited by the accuracy of the quadrature. Then, the Kerr counterparts therefore reproduce the three quasi-Kerr fundamental frequencies to high precision over the whole domain where they exist.

\begin{figure*}
\centering
\includegraphics[width=\textwidth]{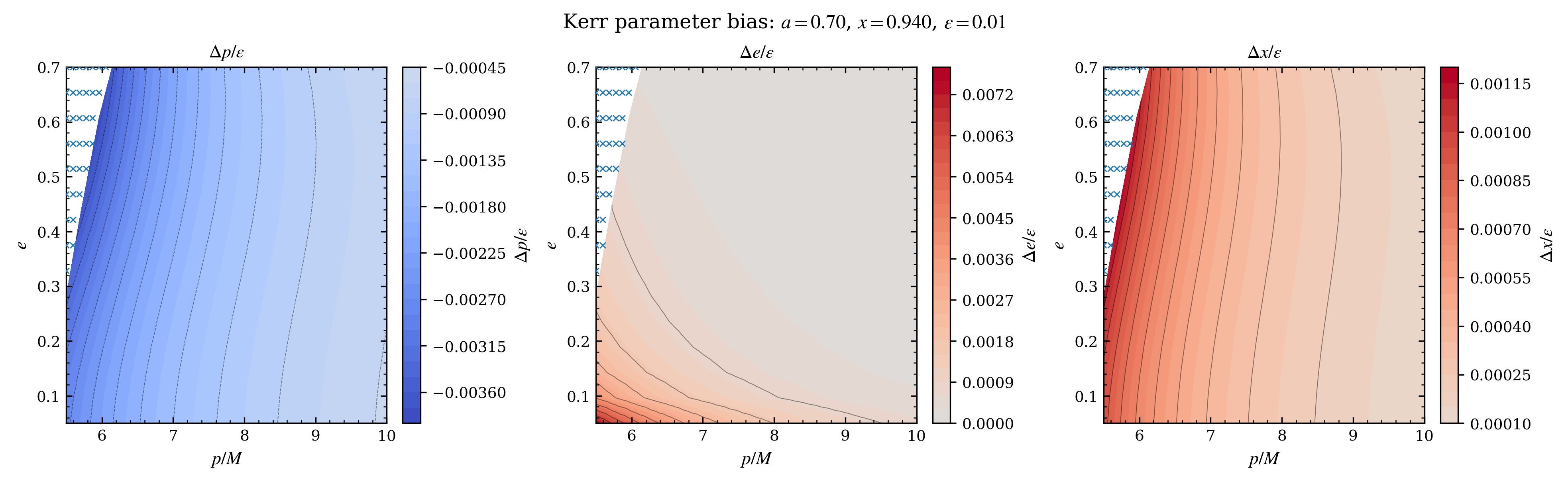}
\caption{Normalized bias in the orbital parameters of the Kerr counterpart, $\Delta p/\epsilon$ (left panel), $\Delta e/\epsilon$ (middle), and $\Delta x/\epsilon$ (right), over the $(p,e)$ plane of quasi-Kerr source orbits, for $a=0.7\,M$, $x=0.940$ ($\iota=20^\circ$), and $\epsilon=0.01$. 
Crosses mark bound source orbits, close to the separatrix, whose Kerr counterpart would lie beyond the Kerr separatrix, so that no bound Kerr geodesic reproduces their fundamental frequencies. Over the whole domain where the Kerr counterpart exists, it is tighter ($\Delta p<0$), more eccentric ($\Delta e>0$), and less inclined ($\Delta x>0$) than the source orbit.}
\label{fig:kerr_bias_maps}
\end{figure*}

For every pair of orbits, we find that the parameter bias $\Delta\boldsymbol{\lambda}$ follows a clear pattern. Figure~\ref{fig:kerr_bias_maps} shows the normalized biases in  the orbital parameters, $\Delta p/\epsilon$, $\Delta e/\epsilon$, $\Delta x/\epsilon$ over the sampled $(p,e)$ domain. We see that, in all cases and for a positive $\epsilon$, the Kerr orbit that mimics the quasi-Kerr geodesic by matching the same fundamental frequencies is more compact ($\frac{\Delta p}{\epsilon}<0$), more eccentric ($\frac{\Delta e}{\epsilon}>0$) and less inclined ($\frac{\Delta x}{\epsilon}>0$) than the original quasi-Kerr orbit. We can see from Figure~\ref{fig:kerr_bias_maps} that this correlated displacement in $(p,e,x)$ grows towards the strong-field region, where the quadrupolar deviation is largest. 

\subsection{Robustness}\label{subsec:robustness}
We have checked that these results hold for other spins and inclinations, $a=\{0.3,0.7,0.9\}\,M$ and $\iota=20^\circ$, $45^\circ$, using in each case a grid of $250$ bound quasi-Kerr source orbits in the $(p,e)$ plane, with $\epsilon=0.01$ (see Table~\ref{tab:robustness_scans}). As in Sec.~\ref{subsec:mimic}, for most source orbits there is a bound Kerr counterpart with the same three fundamental frequencies, while for the others the would-be Kerr counterpart lies beyond the Kerr separatrix. For all the matched orbits, the median relative residuals lie between $8.8\times10^{-15}$ and $2.5\times10^{-14}$, and the sign pattern of the bias found above, $\Delta p/\epsilon<0$, $\Delta e/\epsilon>0$, and $\Delta x/\epsilon>0$, holds in every configuration.

\begin{table*}[t]
\caption{Frequency matching for different spins $a$ and inclinations $\iota$, for a grid of $250$ bound quasi-Kerr source orbits in the $(p,e)$ plane, with $\epsilon=0.01$. The third column gives the number of source orbits that admit a bound Kerr counterpart; for the remaining ones, the would-be counterpart lies beyond the Kerr separatrix. The median and maximum relative residuals measure the accuracy of the frequency matching, and the remaining columns give the minimum and maximum of the normalized biases over the matched orbits. In all cases, the Kerr counterpart is tighter ($\Delta p<0$), more eccentric ($\Delta e>0$), and less inclined ($\Delta x>0$) than the source orbit.}
\label{tab:robustness_scans}
\begin{ruledtabular}
\begin{tabular}{ccccccccccc}
$a$ & $\iota$ & Success & Median & Max. &
Min. & Max. & Min. & Max.  & Min.  & Max.  \\
$(M)$  & $({}^\circ)$  & Rate & residual & residual & $\Delta p/\epsilon$ & $\Delta p/\epsilon$ & $\Delta e/\epsilon$ & $\Delta e/\epsilon$ & $\Delta x/\epsilon$ & $\Delta x/\epsilon$ \\
\hline\\[-2mm]
0.3 & 20 & 154/250 & $1.33\times10^{-14}$ & $2.74\times10^{-12}$ & $-3.00\times10^{-3}$ & $-1.12\times10^{-3}$ & $4.47\times10^{-5}$ & $6.93\times10^{-3}$ & $6.60\times10^{-4}$ & $2.67\times10^{-3}$ \\[1mm]
0.3 & 45 & 141/250 & $1.30\times10^{-14}$ & $7.30\times10^{-12}$ & $-6.65\times10^{-4}$ & $-2.57\times10^{-4}$ & $1.04\times10^{-5}$ & $1.40\times10^{-3}$ & $1.56\times10^{-4}$ & $5.81\times10^{-4}$ \\[1mm]
0.7 & 20 & 236/250 & $8.77\times10^{-15}$ & $5.17\times10^{-12}$ & $-3.68\times10^{-3}$ & $-5.74\times10^{-4}$ & $2.36\times10^{-5}$ & $7.51\times10^{-3}$ & $1.12\times10^{-4}$ & $1.15\times10^{-3}$  \\[1mm]
0.7 & 45 & 208/250 & $2.46\times10^{-14}$ & $3.90\times10^{-12}$ & $-6.32\times10^{-4}$ & $-1.40\times10^{-4}$ & $5.62\times10^{-6}$ & $1.42\times10^{-3}$ & $2.89\times10^{-5}$ & $2.01\times10^{-4}$  \\[1mm]
0.9 & 20 & 250/250 & $9.34\times10^{-15}$ & $5.88\times10^{-12}$ & $-5.23\times10^{-3}$ & $-4.81\times10^{-4}$ & $2.02\times10^{-5}$ & $6.39\times10^{-3}$ & $6.08\times10^{-5}$ & $8.86\times10^{-4}$  \\[1mm]
0.9 & 45 & 248/250 & $1.76\times10^{-14}$ & $2.41\times10^{-12}$ & $-1.11\times10^{-3}$ & $-1.16\times10^{-4}$ & $4.85\times10^{-6}$ & $1.58\times10^{-3}$ & $1.67\times10^{-5}$ & $2.18\times10^{-4}$ \\
\end{tabular}
\end{ruledtabular}
\end{table*}

\section{From geodesic degeneracy to inspiral distinguishability}\label{sec:part2}
In Sec.~\ref{sec:geodesic-confusion}, we showed that a bound quasi-Kerr geodesic always has a Kerr counterpart that reproduces its three fundamental frequencies, provided this counterpart lies within the domain of bound Kerr orbits, which is the case for most of the orbits considered. 
The trajectory of an EMRI, however, is not a geodesic but an adiabatic inspiral. In this section, we include radiation reaction and evolve both the quasi-Kerr source orbit and its Kerr counterpart. 
Although their frequencies coincide initially, they evolve at different rates: the two orbits have different orbital parameters, and the quadrupole deviation modifies the dependence of the frequencies on these parameters. The frequencies therefore drift apart, and the resulting mismatch accumulates as a growing dephasing. 
In Sec.~\ref{subsec:lifetime}, we quantify this effect by using a measure of the confusion lifetime. Later, in Sec.~\ref{subsec:evolving-bias}, we track the evolution of the parameter bias along the inspiral and compare it with the geodesic bias of Sec.~\ref{sec:geodesic-confusion}.

\subsection{Adiabatic inspiral scheme}
In order to follow the inspiral in time, we use an adiabatic scheme in which the constants of motion evolve under the approximate orbit-averaged fluxes of Ref.~\cite{Gair:2005ih}. which combine post-Newtonian expressions for generic orbits with fits to Teukolsky-based fluxes for nearly circular orbits.    
A simplification that we introduce in our analysis is that the quasi-Kerr source is evolved with the same flux formulas as its Kerr counterpart, evaluated at its own orbital parameters $(p,e,x)$, while its fundamental frequencies are obtained at each step from Eq.~\eqref{eq:freq_shift}. In particular, the $O(\epsilon)$ modification of the fluxes due to the quadrupole deviation is neglected (see assumption A3). In future work, we will consider the inclusion of these terms.
On the other hand, since in our study we are not interested in the computation of the waveforms emitted by the EMRI system, we avoid integrating the equations of motion by just following the evolution of the orbital parameters using the adiabatic prescription just mentioned.  
In other words, the inspiral is described as a sequence of bound geodesics whose orbital parameters, or equivalently constants of motion, we track in time.  
We start with the EMRI system in an initial bound geodesic with orbital parameters $(p^{}_{(0)},e^{}_{(0)},x^{}_{(0)})$. We then compute the corresponding constants of motion $(E^{}_{(0)},L^{}_{z(0)},Q^{}_{(0)})$.  The next step is to compute the associated GW fluxes, using the prescription of Ref.~\cite{Gair:2005ih}. From the fluxes, we obtain the change in the constant of motions over a given time step, chosen short compared with the radiation-reaction timescale, so that the change of the orbit over each step is small.
The step is taken to be an integer multiple of either the geodesic azimuthal or radial periods. 
Then, we obtain the constants of motion of the next geodesic,
$(E^{}_{(1)},L^{}_{z(1)},Q^{}_{(1)})$, and from them the new orbital parameters,
$(p^{}_{(1)},e^{}_{(1)},x^{}_{(1)})$. 
Along the evolution, we also integrate the orbital phases, $d\Phi^{i}/dt=\Omega^{i}$, from which we compute the dephasing.
We repeat this procedure until the final time or until the orbit reaches the separatrix and the secondary plunges.

We have developed a particular implementation of this scheme that is a Python version of the numerical codes used in Ref.~\cite{Amaro-Seoane:2012jcd}, which was based on the expressions given in the appendices of Ref.~\cite{Sopuerta:2011te} and on the prescription for the fluxes of Ref.~\citealt{Gair:2005ih}.  In our computations, the primary has a mass $M=10^{6}\,M_\odot$ and the secondary object has a mass $\mu=10\,M_\odot$, which gives a mass ratio $q=\mu/M=10^{-5}$, and at each geodesic of the sequence we add the first-order frequency shift of Sec.~\ref{subsec:dynamics} to obtain the quasi-Kerr fundamental frequencies.

\subsection{The confusion lifetime}\label{subsec:lifetime}
Following the previous discussion, we start from a quasi-Kerr orbit with orbital parameters $\lamqK(0)=(p_0,e_0,x_0)$ and evolved it under adiabatic radiation reaction. The result is a trajectory in \emph{phase space} (in the space of orbital parameters), that is $\lamqK(t)$. 
Using the first-order frequency shift of Sec.~\ref{subsec:dynamics}, we obtain also the three evolving quasi-Kerr fundamental frequencies $\Omega_i^{\rm qK}(t)$. 
At $t=0$, we also construct, using the scheme developed in Sec.~\ref{subsec:mimic}, a Kerr counterpart orbit whose frequencies match the three frequencies of $\lamqK(0)$, and we evolve it in parallel using the same radiation-reaction prescription, resulting in a new Kerr counterpart orbit $\lamK(t)$ with $\Omega_i^{K,{\rm fixed}}(t)$. 
Since the two orbits have slightly different orbital parameters and different frequency maps, their frequencies drift apart under radiation reaction and, starting from equal initial phases, accumulate the dephasing
\begin{equation}
\Delta\Phi^{}_i(t) = \int_0^t \big[\Omega_i^{\rm qK}(t')-\Omega_i^{K,\rm fixed}(t')\big]\,dt' \,.
\label{eq:dephasing}
\end{equation}
In this work, we define the confusion lifetime as the time at which the dephasing of any of the three orbital phases first reaches one radian,
\begin{equation}\label{eq:Tconf}
\Tconf = \min^{}_t\Big[\max^{}_i|\Delta\Phi^{}_i(t)|=1\Big]\,.
\end{equation}
The choice of the threshold of one radian because it is commonly assumed to be the standard threshold at which two waveforms can become distinguishable in the strong-signal regime~\cite{Watarai_2025, Li_2026}. This choice, and its dependence on the signal-to-noise ratio, are examined in detail in Sec.~\ref{subsec:threshold}.

\begin{figure*}[t] 
\centering
\includegraphics[width=\textwidth]{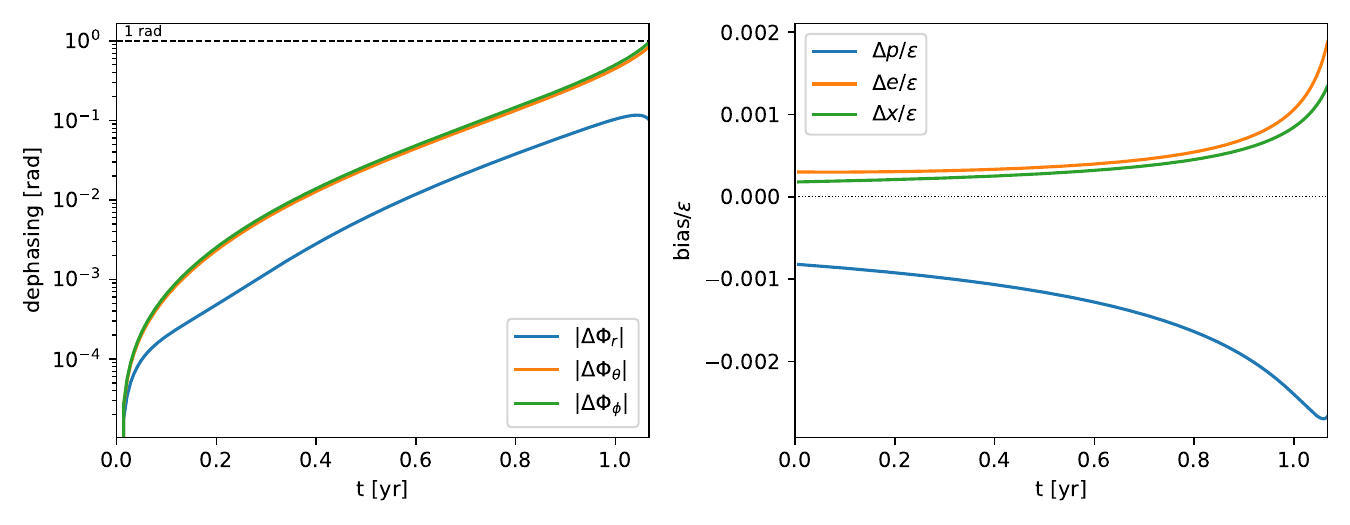}
\caption{Strong-field source ($p_0=8$, $e_0=0.2$) with $a=0.7\,M$, $\iota=20^\circ$, and $\epsilon=0.01$. The EMRI primary has a mass of $M = 10^6\,M_\odot$ and the secondary of $\mu=10\,M_\odot$. The left panel shows the accumulated dephasing $|\Delta\Phi_i|$ of the three orbital phases, with the dashed line defining the one-radian threshold that defines $\Tconf$ [Eq.~\ref{eq:Tconf}]. The right panel shows the time-dependent parameter bias $\Delta\lambda/\epsilon$ between the instantaneous frequency-matched Kerr counterpart orbit and the source orbit (see Sec.~\ref{subsec:evolving-bias}).}
\label{fig:dephasing_p8}
\end{figure*}

\begin{figure*}[t] 
\centering
\includegraphics[width=\textwidth]{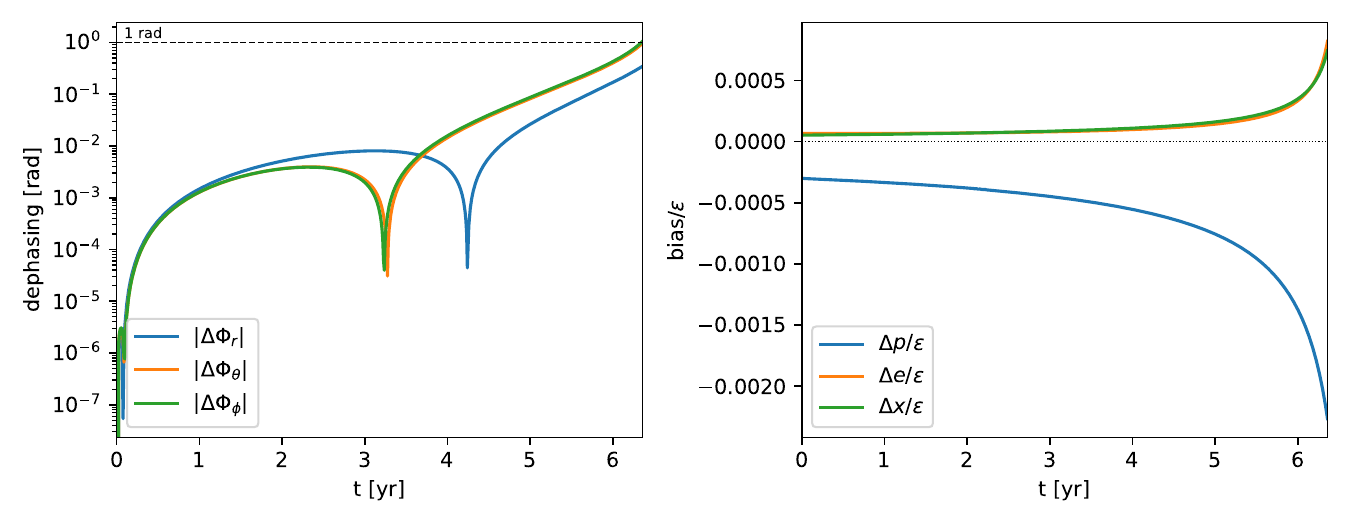}
\caption{Weak-field source ($p_0=12$, $e_0=0.2$) with the same parameters as in Fig.~\ref{fig:dephasing_p8}. The left panel shows the accumulated dephasing $|\Delta\Phi_i|$ of the three orbital phases, with the dashed line defining the one-radian threshold that defines $\Tconf$ (Eq.~\ref{eq:Tconf}). The right panel shows the time-dependent parameter bias $\Delta\lambda/\epsilon$ between the instantaneous frequency-matched Kerr orbit and the source.}
\label{fig:dephasing_p12}
\end{figure*}

Figures~\ref{fig:dephasing_p8} and~\ref{fig:dephasing_p12} show the dephasing (left panel) for two representative sources with $e_0=0.2$. For the strong-field source with $p_0=8$ (Fig.~\ref{fig:dephasing_p8}), we show how the polar and azimuthal dephasings cross the one-radian threshold after $\approx1.1$~years. On the other hand, for the weak-field source with $p_0=12$ (Fig.~\ref{fig:dephasing_p12}) we show that they do so only after $\approx6.3$\,yr. In both cases, the polar and azimuthal components lead the radial one, since the  mass quadrupole deviation mainly affects the precession frequencies $\Omega_\theta,\Omega_\phi$ (periastron and nodal precession), to which the dephasing is most sensitive, whereas the radial frequency $\Omega_r$ is much less affected. If we compare to the LISA observation time, which is set around $\sim4.5$~years, we can conclude that only the strong-field source becomes deconfused (distinguishable) within the nominal lifetime of the mission, whereas the weak-field will not. 

\begin{figure}[ht]
\centering
\includegraphics[width=\columnwidth]{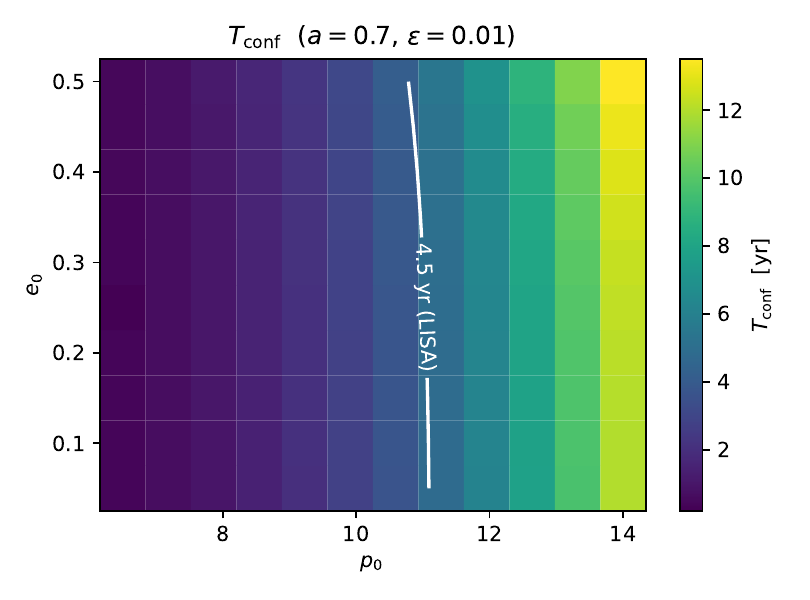}
\caption{Confusion lifetime $\Tconf$ over the initial $(p_0,e_0)$ plane for
$a=0.7\,M$, $\iota=20^\circ$ and $\epsilon=0.01$. The central object has a mass of $M = 10^6\,M_\odot$ and the secondary object has $\mu=10\,M_\odot$. The
white contour marks $\Tconf$ equal to the nominal LISA observation time. Sources
below/left of it deconfuse within the mission, while those above/right remain confused.}
\label{fig:tconf_map}
\end{figure}

We have repeated this procedure over a grid of source orbits in the $(p_0,e_0)$ plane, at fixed values: $a=0.7$, $\iota=20^\circ$, and $\epsilon=0.01$. We obtain the map of confusion lifetimes shown in Fig.~\ref{fig:tconf_map}. From this result we can conclude two separate things. First, $\Tconf$ is controlled mainly by the initial semi-latus rectum $p_0$, and to a lesser extent by the eccentricity: sources that start deeper in the strong-field regime become distinguishable faster. 
The confusion lifetime $\Tconf$ ranges from $\approx1.1$~yr at $p_0=8$ to $\approx6.3$~yr at $p_0=12$ for an EMRI primary mass of $10^6\,M_\odot$. 
Second, the contour $\Tconf=T_{\rm obs}$, with $T_{\rm obs}=4.5$\,yr the nominal duration of the LISA science phase, divides the plane into two regions: The sources to its left (smaller $p_0$) become distinguishable within the mission nominal duration, whereas sources to its right remain confused throughout it.
This is the main result of this work: radiation reaction neither solves the confusion problem nor leaves it unsolved, but gives it a finite lifetime, and whether this lifetime is shorter than the duration of the observation depends on where the source lies in parameter space. The location of the contour depends on $\epsilon$, $q$, and $M$ at early times.

\subsection{Distinguishability threshold and its dependence on the SNR}\label{subsec:threshold}
The confusion lifetime of Eq.~\eqref{eq:Tconf} depends on the threshold adopted for the accumulated dephasing. We adopted one radian as a standard threshold for signals to de-confuse in the strong field, but this value is not universal, since whether two signals can actually be distinguishable depends on the signal-to-noise ratio (SNR). 
Two waveforms $h_{\rm qK}$ and $h_{\rm K}$ are distinguishable when the noise-weighted norm of their difference satisfies~\cite{Cutler:1994ys,Lindblom:2008cm,Baird:2012cu}
\begin{equation}
\langle \delta h \mid \delta h \rangle \gtrsim 1\,, \qquad 
\delta h = h^{}_{\rm qK}-h^{}_{\rm K}\,,
\label{eq:lindblom}
\end{equation}
where $\langle\cdot\mid\cdot\rangle$ is the inner product 
\begin{equation}
\langle h_{1}|h_{2}\rangle=4\,{\rm Re}\int_{0}^{\infty}\frac{\tilde h_{1}(f)\,\tilde h_{2}^{*}(f)}{S_{n}(f)}\,df\,,
\label{eq:inner-product}
\end{equation}
which is weighted by the one-sided noise power spectral density of the detector. In this expression,  $\tilde{h}_{1,2}$ denotes the Fourier transform of $h_{1,2}$ and the asterisk complex conjugation.
For LISA, the data consist of time-delay interferometry (TDI) combinations of the interferometric measurements~\cite{Tinto:2020fcc}, which can be chosen as three channels, $I\in\{A,E,T\}$, with uncorrelated noise~\cite{Prince:2002hp}. The noise-weighted inner product between two signals $h_1$ and $h_2$ is then the sum of the contributions of the three channels,
\begin{equation}
\langle h_{1}|h_{2}\rangle=4\,{\rm Re}\sum_{I\in\{A,E,T\}}\int_{f_{\min}}^{f_{\max}}\frac{\tilde h^{I}_{1}(f)\,\tilde h^{I*}_{2}(f)}{S^{\alpha}_{n}(f)}\,df\,,
\label{eq:inner-product-lisa}
\end{equation}
where now $S^{\alpha}_{n}$ is the one-sided noise power spectral density of that channel, $[f_{\min},f_{\max}] = [10^{-4},1]$\,Hz is the LISA frequency band. The response $\tilde h^{I}$ includes the amplitude, phase, and Doppler modulations induced by the orbital motion of the constellation, which are significant for EMRIs that remain in band for years. 
In line with assumption (A6), the sum can be approximated by a single effective channel with the sky- and polarization-averaged sensitivity curve of LISA~\cite{Robson:2018ifk}. Since the detector enters our analysis only through the SNR, $\rho^2=\langle h\mid h\rangle$, and the rate $d\rho^{2}/dt$ at which it accumulates, this approximation affects only their values, not the form of our results.

In our case, the two waveforms that we compare have nearly equal amplitudes, which differ by $O(\epsilon)$ at most, and they differ mainly through the accumulated dephasing $\Delta\Phi(t)$, which varies slowly compared with the orbital phases. Consider first a single harmonic, $h=A(t)\cos\Phi(t)$. For $|\Delta\Phi|\ll1$, the difference between the two signals is, to leading order, $\delta h\simeq-A\,\Delta\Phi\,\sin\Phi$: the signal shifted by a quarter of a cycle and multiplied by $\Delta\Phi$. If $\Delta\Phi$ were constant, this would give $\langle\delta h|\delta h\rangle\simeq\rho^{2}\Delta\Phi^{2}$. Since $\Delta\Phi$ grows in time, however, each portion of the signal contributes according to the SNR accumulated over it, and averaging over many cycles we find
\begin{equation}
\langle\delta h|\delta h\rangle\simeq\int_{t_{0}}^{t_{0}+T}\frac{d\rho^{2}}{dt}\,\Delta\Phi^{2}(t)\,dt\equiv\rho^{2}\,\Delta\Phi_{\rm rms}^{2}\,,
\label{eq:dhdh-dephasing}
\end{equation}
where $\Delta\Phi_{\rm rms}$ is the SNR-weighted root-mean-square dephasing over the observation time $T$. For a multi-harmonic EMRI signal, the same expression applies to each harmonic, with its own dephasing $\Delta\Phi_{mkn}$, and, neglecting the overlap between different harmonics, the total $\langle\delta h|\delta h\rangle$ is the sum of their contributions. The condition of Eq.~\eqref{eq:lindblom} then becomes a threshold on the dephasing,
\begin{equation}
\Delta\Phi_{\rm rms}\gtrsim\frac{1}{\rho}\,,
\label{eq:dphi_crit}
\end{equation}
which, for typical EMRI SNRs $\rho\sim20$--$50$, corresponds to $\Delta\Phi_{\rm rms}\sim(2$--$5)\times10^{-2}$\,rad, much smaller than 1\,rad. 
Note that not all of the dephasing is observable, however: a constant phase offset and a dephasing that grows linearly in time can be absorbed by readjusting the reference phase and frequency of the template, so that only the remaining part of $\Delta\Phi(t)$ contributes to Eq.~\eqref{eq:dhdh-dephasing}.

\begin{figure}[ht]
\centering
\includegraphics[width=\columnwidth]{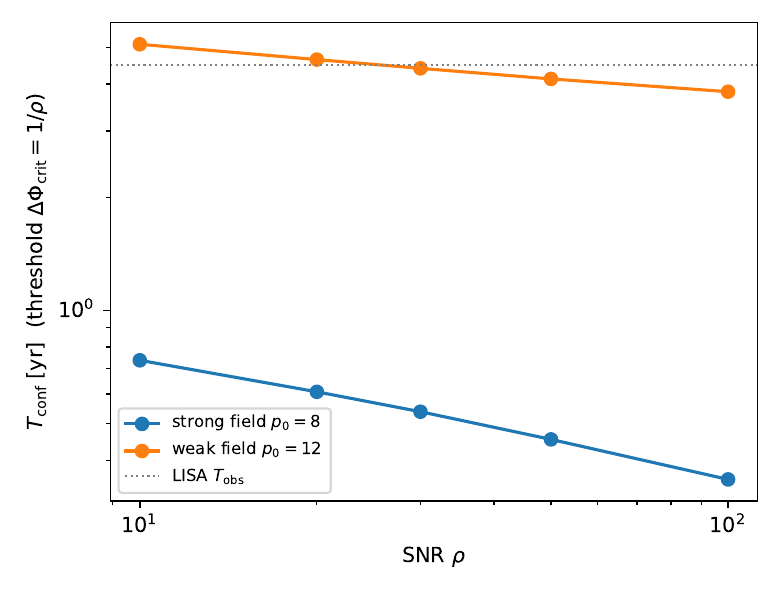}
\caption{Confusion lifetime $\Tconf$, in years, as a function of the SNR $\rho$, using the dephasing threshold $1/\rho$ of Eq.~\eqref{eq:dphi_crit}, for the strong-field ($p_0=8$) and weak-field ($p_0=12$) sources of Figs.~\ref{fig:dephasing_p8} and~\ref{fig:dephasing_p12}. The dotted line marks the nominal duration of the LISA mission science phase, $4.5$\,yr. 
Increasing the SNR, and hence lowering the threshold, shortens $\Tconf$ only mildly and leaves the ordering of the two sources unchanged.}
\label{fig:tconf_snr}
\end{figure}

With the threshold of Eq.~\eqref{eq:dphi_crit}, the one-radian criterion would correspond to $\rho\sim1$, that is, to an extremely weak signal. Since LISA EMRIs are expected to have SNRs around $\rho\sim20$--$100$, our choice is conservative, in the sense that it overestimates $\Tconf$: for realistic SNRs the degeneracy breaks earlier. 
To quantify this effect, Fig.~\ref{fig:tconf_snr} shows $\Tconf$ computed with the threshold $1/\rho$ for our two representative orbits. Lowering the threshold from 1 to $1/100$\,rad, which corresponds to $\rho=100$, shortens $\Tconf$ by less than a factor of 3: from $1.1$ to $0.4$\,yr for $p_0=8$, and from $6.3$ to $3.8$\,yr for $p_0=12$. 
For a dephasing growing quadratically in time, as it does at early times, the same reduction of the threshold would shorten $\Tconf$ by a factor of 10. The much weaker dependence we find reflects the steep rise of the dephasing as the orbit approaches plunge. The confusion lifetime is therefore robust to the choice of threshold, and we expect the structure of $\Tconf$ across the $(p_0,e_0)$ plane, in particular its strong dependence on $p_0$, to be preserved.

\subsection{Time-dependent parameter bias}\label{subsec:evolving-bias}
In this section we show how the frequency match is not only solved at $t=0$ (as shown in Sec.~\ref{subsec:mimic}) but at every instant along the inspiral trajectory since the orbit is locally well approximated by a geodesic. 
Then, at each time $t$, we find the Kerr geodesic whose three fundamental frequencies coincide with the instantaneous frequencies of the evolving quasi-Kerr source, with orbital parameters $\lamKstar(t)$. We call this geodesic the instantaneous Kerr counterpart. 
Unlike the counterpart of Sec.~\ref{subsec:lifetime}, which is matched only at $t=0$ and then evolved under radiation reaction, the sequence of instantaneous counterparts is not, in general, a Kerr inspiral: it describes the orbit that a Kerr analysis of a short stretch of data around time $t$ would infer.
We then define a time-dependent parameter bias as the difference between the two sets of parameters defines
\begin{equation}
\Delta\boldsymbol{\lambda}(t)=\lamKstar(t)-\lamqK(t)\,,
\label{eq:biast}
\end{equation}
The right panels of Figs.~\ref{fig:dephasing_p8} and~\ref{fig:dephasing_p12} show the time-dependent parameter bias $\Delta\boldsymbol{\lambda}(t)/\epsilon$ for the two representative sources in the strong field (Fig.~\ref{fig:dephasing_p8}) and in the weak field (Fig.~\ref{fig:dephasing_p12}). 
We conclude that the inferred parameter bias obtained in Sec.~\ref{subsec:mimic} ($\Delta p/\epsilon<0$, $\Delta e/\epsilon>0$, $\Delta x/\epsilon>0$) persists along the whole inspiral. The three component grow in magnitude as the inspiral moves deeper into the strong field region, where the quadrupole correction is largest.

\section{Remarks and Conclusions}\label{sec:conclusion}

EMRI observations with LISA will allow us to map the multipolar structure of massive compact objects with unprecedented precision, but this program faces a fundamental obstacle: the effect of a deviation from the Kerr geometry on the orbital frequencies can be mimicked by a change in the orbital parameters. In this work, we have quantified how long this confusion survives for generic (eccentric and inclined) orbits around a quasi-Kerr object with a deviation $\epsilon$ in its mass quadrupole moment, first at the geodesic level and then under adiabatic radiation reaction.

At the geodesic level, the confusion is exact. For every bound quasi-Kerr orbit we considered, there is a Kerr geodesic around a BH with the same mass and spin that reproduces the three fundamental frequencies of the source orbit, provided that this counterpart lies within the domain of bound Kerr orbits, which is the case except for a few source orbits close to the separatrix. 
Moreover, the frequency match comes with a systematic bias in the orbital parameters: across the whole sampled parameter space, and for all the spins and inclinations considered, the Kerr counterpart is tighter, more eccentric, and less inclined than the source orbit ($\Delta p/\epsilon<0$, $\Delta e/\epsilon>0$, and $\Delta x/\epsilon>0$). An analysis based on Kerr templates would therefore not only miss the deviation, but would also return systematically biased orbital parameters.

Radiation reaction breaks this degeneracy, but not immediately. A Kerr geodesic matched to the quasi-Kerr orbit at a given instant evolves differently, and the two systems accumulate a dephasing. The time it takes for this dephasing to reach one radian, the confusion lifetime $\Tconf$, is governed mainly by the initial semi-latus rectum $p_0$. For our fiducial configuration ($a=0.7\,M$, $\iota=20^\circ$, $\epsilon=0.01$, $M=10^{6}\,M_\odot$, and $\mu=10\,M_\odot$), sources starting at $p_0\lesssim11$ become distinguishable within the nominal $4.5$-yr LISA mission, while those starting farther out remain confused throughout it. Radiation reaction therefore neither solves the confusion problem nor leaves it unsolved: it gives it a finite lifetime, and whether this lifetime is shorter than the observation depends on where the source lies in parameter space. At the same time, the parameter bias found at the geodesic level persists along the whole inspiral, and grows as the orbit moves deeper into the strong-field regime.

These conclusions are robust to the choice of the distinguishability threshold. For an SNR $\rho$, two signals become distinguishable once their SNR-weighted dephasing reaches $\sim1/\rho$ (Sec.~\ref{subsec:threshold}), well below one radian for realistic LISA EMRIs ($\rho\sim20$--$100$). Because the dephasing grows steeply as the orbit approaches plunge, lowering the threshold to $1/100$\,rad shortens $\Tconf$ by less than a factor of a few for our representative sources, and we expect the structure of the map, in particular its strong dependence on $p_0$, to be preserved. Sources close to the boundary $\Tconf=T_{\rm obs}$ can still change side. At the SNRs expected for LISA EMRIs ($\rho\sim20$--$50$), the deconfusion boundary moves out only mildly, from $p_0\simeq11$ to $p_0\simeq12$, and stays there. The source with $p_0=12$, which is confused under the one-radian criterion, therefore becomes distinguishable within the nominal mission for $\rho\gtrsim30$.

Our analysis relies on several simplifications, which point to natural extensions. First, the mass and spin of the Kerr counterpart were held fixed; allowing them to vary, together with all the other source parameters, as in a full Bayesian analysis, may extend the confusion. Second, both systems were evolved with the same flux formulas. Missing the correction to the fluxes induced by the quadrupole deviation, for instance, through the quadrupolar terms of the post-Newtonian fluxes, could improve our estimations. Third, we excluded orbital resonances, near which the frequencies of non-Kerr spacetimes can remain locked during the inspiral~\cite{Apostolatos:2009vu,LukesGerakopoulos:2010rc}, a potentially distinctive signature of a deviation from Kerr that could shorten the confusion further. Finally, our threshold was applied to the orbital phases rather than to the phases of the waveform harmonics, and the detector was idealized.

Beyond these refinements, the lifetime map can be extended over spin, inclination, and deviation amplitude, and validated with waveform overlaps, using numerical-kludge waveforms~\cite{Babak:2006uv} or, as they become available for generic orbits, fully relativistic waveform models such as \textsc{FastEMRIWaveforms}~\cite{Chua:2020stf,Katz:2021yft,Chapman-Bird:2025xtd}. 
Another open question is whether the sequence of instantaneous Kerr counterparts, which is not in general a Kerr inspiral, can be approximated by a physical Kerr inspiral once the mass and spin are allowed to vary. Finally, the framework can be extended to deviations in higher multipole moments~\cite{Muguruza:2026ilb,Muguruza:2026hqn}. Together, these steps can consolidate the use of the confusion lifetime as a practical tool for deciding which LISA EMRIs can test the Kerr hypothesis, and which ones will be limited by the confusion problem.

\begin{acknowledgments}
PFM and CFS are supported by contracts PID2022-137674NB-I00/AEI/10.13039/501100011033 and PID2025-173920NB-C21/AEI/10.13039/501100011033 (Spanish Ministry of Science and Innovation) and 2025 SGR 00191 (AGAUR, Generalitat de Catalunya). 
This work was also partially supported by the program Unidad de Excelencia Mar\'{\i}a de Maeztu CEX2020-001058-M, (Spanish Ministry of Science and Innovation, MCIN/AEI/10.13039/501100011033), and by the MaX-CSIC Excellence Award MaX4-SOMMA-ICE. PFM also acknowledges financial support from Spanish grant PRE2022-101913 funded by the Spanish Ministry of Science and Innovation.
\end{acknowledgments}

~

\noindent \text{\em Data availability.} The data and numerical codes are available from the authors upon reasonable request.

\appendix

\section{Action-Angle variables for Kerr bound geodesics}
\label{app:action-angle-variables}
Bound timelike geodesics of the Kerr spacetime form an integrable Hamiltonian system (see, e.g.~\cite{Jose:1998bt}). 
Fixing the mass of the test body (the EMRI secondary), $\mu$ (we set $\mu=1$), and using the Boyer-Lindquist time $t$ as the evolution parameter, we can solve the normalization condition $g^{\alpha\beta}p_\alpha p_\beta=-\mu^2 = -1$ for the conjugate momentum $p_t$ to obtain the reduced Hamiltonian, $E=-p_t=H(r,\theta,\phi,p_r,p_\theta,p_\phi)$, which governs  
the evolution in $t$ for our three degrees of freedom system, i.e. $(r,\theta,\phi)$.

The level sets of the constants of motion are compact three-dimensional tori, and the Liouville--Arnold theorem~\cite{Jose:1998bt} guarantees the existence of action-angle variables~\cite{Schmidt:2002qk,Hinderer:2008dm}. The actions are the loop integrals of the canonical momenta over the fundamental cycles of the torus:
\begin{eqnarray}
J^{}_r & = & \frac{1}{2\pi}\oint p^{}_r\,dr=\frac{1}{\pi}\int_{r^{}_p}^{r^{}_a}\frac{\sqrt{R(r)}}{\Delta}\,dr\,,\\[2mm]
J^{}_\theta & = & \frac{1}{2\pi}\oint p^{}_\theta\,d\theta=\frac{2}{\pi}\int_{\theta^{}_{\min}}^{\pi/2}\sqrt{\Theta(\theta)}\,d\theta\,,\\[2mm]
J^{}_\phi & = & L^{}_z\,.
\label{eq:actions}
\end{eqnarray}
The actions are constant along each geodesic, and the energy can be expressed as a function $E=E(J_r,J_\theta,J_\phi)$. 
The three fundamental frequencies can be obtained from Hamilton's equations as follows:
\begin{equation}
\Omega^{}_i = \frac{\partial E}{\partial J^{}_i}\,, \qquad   i\in (r,\theta,\phi) \,. 
\end{equation}

\section{Metric functions for the quasi-Kerr metric}\label{app:metric-functions}
The slow-rotation quadrupole functions $F_{1,2}(r,\theta)$, $G_{1}(r,\theta)$ and $H_{1,2}(r,\theta)$ of the HT metric are given in Glampedakis \& Babak~\cite{Glampedakis:2005cf}. After transforming to Boyer--Lindquist coordinates and extracting the first-order perturbation, the contravariant metric reads $g^{\alpha\beta}=g^{\alpha\beta}_{\rm K}+\epsilon\,h^{\alpha\beta}$, whose non-vanishing components, neglecting the $O(a\epsilon)$ terms, are~\cite{Glampedakis:2005cf}
\begin{eqnarray}
h^{tt} & = & \left(1-\tfrac{2M}{r}\right)^{-1}(1-3\cos^2\theta)\,\mathcal{F}^{}_1(r)\,, \\[2mm]
h^{rr} & = & \left(1-\tfrac{2M}{r}\right)(1-3\cos^2\theta)\,\mathcal{F}^{}_1(r)\,, \\[2mm]
h^{\theta\theta} & = & -\frac{(1-3\cos^2\theta)}{r^2}\,\mathcal{F}^{}_2(r)\,, \\[2mm]
h^{\phi\phi} & = & -\frac{(1-3\cos^2\theta)}{r^2\sin^2\theta}\,\mathcal{F}^{}_2(r)\,,
\end{eqnarray}
with $h^{t\phi}=0$, and the radial functions $\mathcal{F}_{1,2}(r)$ given by
\begin{eqnarray}
\mathcal{F}^{}_1(r) & = &
-\frac{5\,(r-M)\,(2M^2+6Mr-3r^2)}{8\,Mr\,(r-2M)} \nonumber\\
& - & \frac{15\,r\,(r-2M)}{16\,M^2}\,\ln\!\frac{r}{r-2M} \,, \\[2mm]
\mathcal{F}^{}_2(r) & = &
\frac{5\,(2M^2-3Mr-3r^2)}{8\,Mr} \nonumber \\
& + & \frac{15\,(r^2-2M^2)}{16\,M^2}\,\ln\!\frac{r}{r-2M}\,.
\end{eqnarray}
Each component of the contravariant perturbation consists of a radial part, $\mathcal{F}_{1,2}(r)$, and the angular factor $(1-3\cos^2\theta)=P_2(\cos\theta)$. The perturbation enters the dynamics through the first-order Hamiltonian $H_1=\tfrac{1}{2}\,h^{\alpha\beta}p_\alpha p_\beta$, whose derivatives in Appendix~\ref{app:actions} share the same angular factor, while the functions $\mathcal{F}_{1,2}(r)$ enter through the radial functions $A,B,C,D,E_\phi,F$ defined there.

\section{Kerr potentials and regularized quadrature}\label{app:quadrature}
For bound Kerr motion the radial potential factorizes as
\begin{equation}
R(r)=(1-E^2)(r^{}_a-r)(r-r^{}_p)(r-r^{}_3)(r-r^{}_4)\,,
\label{eq:R_factorized}
\end{equation}
where $(r_p,r_a)$ are the pericenter and apocenter respectively [see Eq.~\eqref{radial-turning-points}], and $(r_3,r_4)$ are turning points not reachable by the bound trajectories and given by
\begin{eqnarray}
r^{}_{3,4} & = & A^{}_r \pm \sqrt{A_r^2 - B^{}_r}\,, \\[2mm]
A^{}_r & = & \frac{M}{1-E^2}-\frac{1}{2}(r^{}_a + r^{}_p)\,, \\[2mm]
B^{}_r & = & \frac{a^2Q}{(1-E^2)r^{}_a r^{}_p}\,.
\end{eqnarray}
The polar potential, introducing $\zeta=\cos^2\theta$, is
\begin{equation}
\Theta(\zeta)=a^2(1-E^2)(\zeta^{}_+ - \zeta)(\zeta^{}_- - \zeta)\,,
\label{eq:Theta_factorized}
\end{equation}
where $\zeta_-=\cos^2\theta_{\min}$ is the physical polar turning point. Given the structure of the radial and polar potential functions $R(r)$ and $\Theta(\zeta)$, integrals that contain the factor $1/\sqrt{R(r)}$ in the radial case and the factor $1/\sqrt{\Theta(\theta)}$ in the polar case, exhibit divergences at the turning points of the radial and polar motions. For instance, the action derivatives and orbit averages in Appendix~\ref{app:actions}, $X,Y$ and $I_A,\dots,I_F$ in the radial case, and $T_0,T_2$ in the polar case, have integrable square-root singularities at the turning points. To avoid the problems with the radial and polar motion turning points, we can introduce a mapping to two new variables, that take values in the compact interval $[-1,1]$, as follows 
\begin{equation}
r = \frac{pM}{1-eX^{}_{r}}\,,\quad 
\zeta = \zeta^{}_- X_\theta^2\,,\quad 
X^{}_{r}, X^{}_\theta\in[-1,1]\,.
\label{radial-polar-maps}
\end{equation}
Then, it is straightforward to see that the  integrands no longer have singularities, and they are smooth functions whose integrals can be efficiently evaluated using Gauss-Legendre quadrature. 
Indeed, the maps in Eq.~\eqref{radial-polar-maps} cancel the $1/\sqrt{R}$ and $1/\sqrt{\Theta}$ square-root singularities at the turning points and hence, the transformed integrands are smooth on $[-1,1]$ and the Gauss--Legendre quadratures converge exponential as expected for smooth functions (see Sec.~\ref{subsec:validation}). The radial integrals entering the Schmidt derivatives are
\begin{equation}
X = \int_{r^{}_p}^{r^{}_a}\frac{dr}{\sqrt{R(r)}}\,,\qquad
Y = \int_{r^{}_p}^{r^{}_a}\frac{r^2\,dr}{\sqrt{R(r)}}\,.
\label{eq:XY_integrals}
\end{equation}

\section{Action derivatives and orbit-averaged frequency corrections}\label{app:actions}
The quasi-Kerr Hamiltonian is
\begin{equation}
H = \tfrac{1}{2}g_{\rm K}^{\alpha\beta}p^{}_\alpha p^{}_\beta
+ \tfrac{1}{2}\epsilon\, h^{\alpha\beta}p^{}_\alpha p^{}_\beta\equiv H^{}_0 + \epsilon H^{}_1\,,
\end{equation}
with $H_0$ being the Kerr Hamiltonian for test bodies, and from where we get the Kerr geodesic equations of motion. On the mass shell, it takes the value $H_0 =-\mu^2/2$.
Although the quasi-Kerr Hamilton--Jacobi equation is not separable, following from canonical perturbation theory, we can compute the first-order frequency shifts about the integrable unperturbed Kerr problem. Using  action-angle variables, the changes in the frequencies can be evaluated as follows~\cite{Schmidt:2002qk}.
\begin{equation}
\delta\Upsilon^\alpha = \frac{\partial\langle H^{}_1\rangle}{\partial I^{}_\alpha}\,,    
\end{equation}
with $I_\alpha=(-E,J_r,J_\theta,J_\phi)$, and
\begin{eqnarray}
\delta\Upsilon^r & = & 
\frac{\partial H^{}_1}{\partial H^{}_0}\frac{\partial H^{}_0}{\partial J^{}_r}
 + \frac{\partial H^{}_1}{\partial Q}\frac{\partial Q}{\partial J^{}_r}\,, \\[2mm]
\delta\Upsilon^\theta & = & 
\frac{\partial H^{}_1}{\partial H^{}_0}\frac{\partial H^{}_0}{\partial J^{}_\theta} + \frac{\partial H^{}_1}{\partial Q}\frac{\partial Q}{\partial J^{}_\theta} \,.
\end{eqnarray}
The action derivatives follow Schmidt's formalism~\cite{Schmidt:2002qk}. With $k=\zeta_-/\zeta_+$, $\beta=a\sqrt{1-E^2}$, and complete elliptic integrals $K(k),E(k)$, we define $\Lambda=K(k)Y+a^2\zeta_+[K(k)-E(k)]X$. Then
\begin{eqnarray}
\frac{\partial H^{}_0}{\partial J^{}_r} & = & \frac{\pi K(k)}{\Lambda}\,, 
\\[2mm]
\frac{\partial H^{}_0}{\partial J^{}_\theta} & = & \frac{\pi\beta\sqrt{\zeta^{}_+}\,X}{2\Lambda}\,, \\[2mm]
\frac{\partial Q}{\partial J^{}_r} & = & -\frac{2\pi a^2\zeta^{}_+ [K(k)-E(k)]}{\Lambda}\,,\\[2mm]
\frac{\partial Q}{\partial J^{}_\theta} & = & \frac{\pi\beta\sqrt{\zeta^{}_+}\,Y}{\Lambda}\,.
\end{eqnarray}
The derivatives of $H_1$ separate into a radial part and the angular factor $(1-3\cos^2\theta)$,
\begin{eqnarray}
\frac{\partial H^{}_1}{\partial H^{}_0} & = & [A(r)-a^2B(r)](1-3\cos^2\theta)\,, \\[2mm]
\frac{\partial H^{}_1}{\partial Q} & = & \tfrac{1}{2}[F(r)-B(r)](1-3\cos^2\theta)\,,\\[2mm]
\frac{\partial H^{}_1}{\partial E} & = & \left[C(r)E-D(r) -E\,B(r)\cos^2\theta\right] \nonumber \\ 
& \times & (1-3\cos^2\theta)\,, \\[2mm]
\frac{\partial H^{}_1}{\partial L^{}_z} & = & \left[ E^{}_\phi(r) - L_z B(r)\right] (1-3\cos^2\theta)\,.
\end{eqnarray}
The radial functions $A,B,C,D,E_\phi,F$ are given in terms of the functions $\mathcal{F}_{1,2}(r)$, the constants of motion $(E,L_z)$, and the Kerr metric function $\Delta=r^2-2Mr+a^2$: 
\begin{eqnarray}
A(r) & = & \left(1-\frac{2M}{r}\right)\frac{r^2}{\Delta}\,\mathcal{F}_1(r)\,, \\[2mm]
B(r) & = & \frac{\mathcal{F}^{}_2(r)}{r^2}\,, \\[2mm]
C(r) & = & \left(1-\frac{2M}{r}\right)^{-1}\!\mathcal{F}^{}_1(r)\,, \\[2mm]
D(r) & = & \left(1-\frac{2M}{r}\right)\frac{R^{}_1(r)}{\Delta^2}\,\mathcal{F}^{}_1(r)\,, \\[2mm]
E^{}_\phi(r) & = & -\left(1-\frac{2M}{r}\right)\frac{R^{}_2(r)}{\Delta^2}\,\mathcal{F}^{}_1(r)\,, \\[2mm]
F(r) & = & -\left(1-\frac{2M}{r}\right)\frac{\mathcal{F}^{}_1(r)}{\Delta}\,, 
\end{eqnarray}
where
\begin{eqnarray}
R^{}_1(r) & = & a\,(L^{}_z-aE)\,\Delta \nonumber\\
& + & (a^2+r^2)\big[E(a^2+r^2)-aL^{}_z\big]\,, \\[2mm]
R^{}_2(r) & = & (L^{}_z-aE)\,\Delta + a\big[E(a^2+r^2)-aL^{}_z\big] \,.
\end{eqnarray}
Defining the polar integrals
\begin{eqnarray}
T^{}_0 & = & \int_{\theta_{\min}}^{\pi-\theta_{\min}}\frac{1-3\cos^2\theta}{\sqrt{\Theta(\theta)}}\,d\theta\,, \\[2mm]
T^{}_2 & = & \int_{\theta_{\min}}^{\pi-\theta_{\min}}\frac{\cos^2\theta(1-3\cos^2\theta)}{\sqrt{\Theta(\theta)}}\,d\theta\,,
\end{eqnarray}
and the radial integrals
\begin{eqnarray}
I^{}_A & = & \int_{r^{}_p}^{r^{}_a} \frac{A(r)-a^2B(r)}{\sqrt{R(r)}}\,dr\,, \\[2mm] 
I^{}_B & = & \int_{r^{}_p}^{r^{}_a} \frac{B(r)}{\sqrt{R(r)}}\,dr\,, \\[2mm]
I^{}_C & = & \int_{r^{}_p}^{r^{}_a} \frac{C(r)E - D(r)}{\sqrt{R(r)}}\,dr\,, \\[2mm]
I^{}_E & = & \int_{r^{}_p}^{r^{}_a} \frac{E_\phi(r)}{\sqrt{R(r)}}dr\,, \\[2mm]
I^{}_F & = & \int_{r^{}_p}^{r^{}_a} \frac{F(r)-B(r)}{\sqrt{R(r)}}\,dr\,, 
\end{eqnarray}
the averaged Mino-time corrections are given by
\begin{eqnarray}
\langle\delta\Upsilon^t\rangle & = & -\frac{\Upsilon^r_{\rm K}\Upsilon^\theta_{\rm K}}{(2\pi)^2} \left[I^{}_C T^{}_0-E I^{}_B T^{}_2\right]\,,\\[2mm]
\langle\delta\Upsilon^r\rangle & = & \frac{\Upsilon^r_{\rm K}\Upsilon^\theta_{\rm K}}{(2\pi)^2} \left[\frac{\partial H^{}_0}{\partial J^{}_r}I^{}_A T^{}_0 + \tfrac{1}{2}\frac{\partial Q}{\partial J^{}_r}I_FT_0\right]\,,\\[2mm]
\langle\delta\Upsilon^\theta\rangle & = &  \frac{\Upsilon^r_{\rm K}\Upsilon^\theta_{\rm K}}{(2\pi)^2} \left[\frac{\partial H^{}_0}{\partial J^{}_\theta} I^{}_A T^{}_0 + \tfrac{1}{2}\frac{\partial Q}{\partial J^{}_\theta}I^{}_F T^{}_0 \right]\,,\\[2mm]
\langle\delta\Upsilon^\phi\rangle & = & \frac{\Upsilon^r_{\rm K}\Upsilon^\theta_{\rm K}}{(2\pi)^2} \left[I^{}_E T^{}_0 - L^{}_z I^{}_B T^{}_0 \right] \,.
\end{eqnarray}
The observable frequencies (with respect to the Boyer-Lindquist time) are $\Omega_i=\Upsilon_i/\Gamma$ with
$\Gamma\equiv\Upsilon^t$. Then, to the first order in $\epsilon$ they are
\begin{equation}
\delta\Omega^{}_i = \frac{\delta^{}\Upsilon^{}_i\,\Gamma^{}_{\rm K} - \Upsilon_i^{\rm K}\,\delta^{}\Gamma}{\Gamma_{\rm K}^2}\,,
\quad i\in (r,\theta,\phi)\,.
\end{equation}

%\bibliography{references.bib}

%apsrev4-2.bst 2019-01-14 (MD) hand-edited version of apsrev4-1.bst
%Control: key (0)
%Control: author (8) initials jnrlst
%Control: editor formatted (1) identically to author
%Control: production of article title (0) allowed
%Control: page (0) single
%Control: year (1) truncated
%Control: production of eprint (0) enabled
%

\end{document}